\documentclass[10pt,a4paper]{article}
\usepackage[T1]{fontenc}
\usepackage[utf8]{inputenc}
\usepackage[textwidth=16.5cm,top=2.1cm,bottom=2.3cm]{geometry}
\usepackage{newtxtext,newtxmath,amsmath,graphicx,booktabs,array,longtable}
\usepackage[nopatch=footnote]{microtype}
\usepackage[super,comma,sort&compress]{natbib}
\usepackage{caption,placeins,float,xcolor}
\usepackage{hyperref}
\usepackage{bookmark,refcount}
\DeclareRobustCommand{\siplotref}[1]{\hyperlink{page.\getpagerefnumber{#1}}{\ref*{#1}}}

\definecolor{ink}{HTML}{142F49}
\definecolor{navy}{HTML}{215682}
\definecolor{teal}{HTML}{116E6B}
\hypersetup{colorlinks=true,linkcolor=navy,citecolor=navy,urlcolor=teal,
  bookmarksnumbered=true,bookmarksopen=true,bookmarksopenlevel=1,
  pdfdisplaydoctitle=true,pdfstartview=FitH}
\newcommand{\EE}{C_{\mathrm{EE}}}
\newcommand{\Ha}{\mathrm{Ha}}

\newcommand{\papertitle}{Embedding Large Language Models\\in Computational Chemistry Algorithms}
\hypersetup{pdftitle={Embedding Large Language Models in Computational Chemistry Algorithms},pdfauthor={Jianpeng Chen, Cunxi Gong, Zirui Sheng, Jinjun Zeng, and Weitang Li}}
\newcommand{\paperauthors}{Jianpeng Chen, Cunxi Gong, Zirui Sheng, Jinjun Zeng, and Weitang Li$^{\ast}$}
\newcommand{\paperaffiliation}{Guangdong Basic Research Center of Excellence for Aggregate Science, School of Science and Engineering, The Chinese University of Hong Kong (Shenzhen), Shenzhen, Guangdong 518172, P. R. China}
\newcommand{\papercontact}{$^{\ast}$Correspondence: \href{mailto:liwt31@gmail.com}{liwt31@gmail.com}}
\begin{document}
\pdfbookmark[0]{Article}{article}
\begingroup
\clubpenalty=10000
\widowpenalty=10000
\fontsize{10.85}{13.65}\selectfont
\captionsetup{font=small,labelfont=bf,skip=5pt}
\begin{center}
{\color{ink}\fontsize{20}{23}\selectfont\bfseries\papertitle\par}
\vspace{9pt}
{\large\paperauthors\par}
\vspace{4pt}
{\small\paperaffiliation\par\smallskip\papercontact\par}
\end{center}
\medskip
\begingroup
\setlength{\leftskip}{1.5em}\setlength{\rightskip}{1.5em}
\noindent{\bfseries\color{ink}Abstract}\par\smallskip
\noindent%
% ===== abstract.tex =====
Large language models (LLMs) can automate computational chemistry workflows and refine algorithms in response to numerical feedback. In these roles, an LLM works outside the algorithm, performing tasks that a user or developer would otherwise carry out. Here we introduce Agent-Embedded (AE) algorithms, which consult an LLM during execution at decision points that occur too frequently or lie too deep within a calculation for routine human intervention. We apply this approach to quantum and classical algorithms for electronic structure calculations and to molecular dynamics. In noiseless simulations of the adaptive variational quantum eigensolver (ADAPT-VQE), the LLM guided circuit growth and parameter optimization. Across 27 molecular geometries, AE-ADAPT-VQE reduced the number of equivalent energy evaluations by a median of 93.7\% relative to standard ADAPT-VQE. In six matched pairs of 6~ns alanine dipeptide simulations, the mean absolute error in the basin free-energy difference was 0.71~kcal/mol for AE metadynamics and 1.42~kcal/mol for adaptive-width well-tempered metadynamics. For 236 of 240 polycyclic aromatic molecules relevant to aggregation-induced emission, AE searches located candidate minimum-energy conical intersections that met the benchmark criteria. With one default Q-Chem optimization per molecule, 98 candidates passed manual review. These results suggest that LLM inference can be treated as a computational resource called during execution, which opens a new design space for algorithms in computational chemistry.
% ===== end abstract.tex =====
\par
\endgroup
\begin{center}
\includegraphics[width=.60\linewidth]{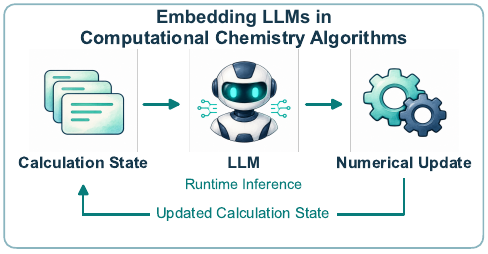}
\end{center}
\setlength{\parfillskip}{0pt plus .93\linewidth}
%
% ===== body.tex =====
%
% ===== introduction.tex =====
\section{Introduction}
Large language models (LLMs) equipped with tools can seek out the evidence they need to pursue a scientific goal.\cite{ReAct,Toolformer} The language model reasons about the task and the available information, chooses a tool, and specifies its inputs. The software running the model calls the tool and returns the result along with relevant observations from earlier steps.\cite{Quntur} The LLM can then pursue a line of inquiry over many steps and revise its plan when evidence challenges an assumption.\cite{Reflexion} Chemists have used these capabilities to plan and carry out syntheses,\cite{ChemCrow,Coscientist} interpret analytical data, and evaluate proposed molecular structures.\cite{AgentsChemReview,WangGNPS2}

In computational chemistry, LLMs translate scientific goals into sequences of calculations. For example, an LLM can turn a natural language request into a quantum chemistry workflow.\cite{ElAgenteQ} To estimate a reaction enthalpy, ChemGraph combines results from separate calculations on reactants and products.\cite{ChemGraphWorkflow} In Q-Planner, the language model specifies how the jobs depend on one another, and a deterministic program executes the plan.\cite{QPlanner} In molecular dynamics, LLM-based tools prepare protein systems, run simulations, and analyze trajectories.\cite{MDCrow,NAMDworkflow} DynaMate prepares inputs for metadynamics and reconstructs free-energy surfaces from simulation output.\cite{DynaMate} To study azobenzene isomerization, researchers used LLMs to coordinate conformational sampling with calculations of infrared and Raman spectra.\cite{ShenAzo} Intermediate results can also guide subsequent calculations. GENIUS can revise input files when an electronic-structure calculation fails to start.\cite{GENIUS} In multireference calculations, LLMs inspect orbitals and electronic states to refine the active space.\cite{Quntur,CASPER} MASTER uses computed CO adsorption energies to select the next catalysts to test.\cite{MasterCO} In mechanistic studies, LLMs characterize saddle points by vibrational analysis and follow reaction paths to identify the species they connect.\cite{Cloudra,CoRAgent}

Researchers have also used LLMs and benchmark results to revise transition-state search code,\cite{MeissnerTS} develop quantum algorithms for molecular ground states,\cite{Hive} and design variational quantum circuits.\cite{LLMVQC} For a fixed circuit, an LLM can use computed energies to optimize the circuit parameters.\cite{ProgrammingQC} Optimization is one of many operations in a molecular calculation. Algorithm design also entails deciding when to invoke each operation, how much work to devote to it, and what to do next.\cite{BiedenkappDAC,NextEval} Many methods make these decisions through rules that respond to intermediate results.\cite{Grimsley2019,BarducciWT,MaedaBP} Such rules are hard to specify when the implications of an observation depend on how the calculation reached its present state.

Here we introduce \emph{Agent-Embedded} (AE) algorithms for computational chemistry (Figure~\ref{fig:workflow}). An AE algorithm calls an LLM during execution to interpret intermediate results and choose the next numerical operation. The LLM can request further evidence and assess the effects of a choice before proceeding. This makes it possible to draw on chemical reasoning at decision points that occur too frequently or lie too deep in the calculation for a chemist to supervise individually.

We examine how this approach works in three settings. Quantum algorithms can estimate molecular ground-state energies.\cite{AspuruGuzik2005,Peruzzo2014,McClean2016} Repeated measurements account for much of the cost of variational approaches.\cite{Gonthier2022} In simulations of the adaptive variational quantum eigensolver (ADAPT-VQE),\cite{Grimsley2019,Claudino2020} \mbox{AE-ADAPT-VQE} decides when to measure gradients, expand the circuit, or optimize its parameters. In molecular dynamics (MD),\cite{Rahman1964} metadynamics (MetaD) promotes transitions between conformations by adding a bias.\cite{Laio2002,BarducciWT,Ala4Explore} \mbox{AE-MetaD} assesses the conformations sampled so far to adjust the bias for the next segment. In photochemistry, low-energy crossings can provide routes for nonradiative relaxation.\cite{EthyleneCI} In searches for minimum-energy conical intersections (MECIs),\cite{Bearpark1994,LevinePenalty,MaedaBP} \mbox{AE-MECI} uses the outcome of one geometry optimization to plan the next. We examine how these decisions affect computational cost and the chemical conclusions a calculation supports.
\space% ===== end introduction.tex =====
%
% ===== framework.tex =====
\section{Results and Discussion}
\subsection{Decision Points in AE Algorithms}
In an AE algorithm, the task instructions specify a chemical objective and the operations available to the LLM. At each decision, the program supplies observations from the calculation, executes the selected operation, and records its outcome (Figure~\ref{fig:workflow}). The interval between decisions depends on the information needed. AE-ADAPT-VQE can request additional gradients at an unchanged wave function. AE-MetaD chooses a bias for the next 300~ps of dynamics. In AE-MECI, the outcome of an entire geometry optimization can inform the next search.

We evaluated circuit construction by the cost of reaching a common stopping condition and by the energy error relative to full configuration interaction (FCI). At fixed simulation time, we assessed conformer discovery and free-energy estimation separately. For each molecule we compared a single Q-Chem penalty optimization with an AE-MECI search that could use several optimizations.

\begin{figure}[!htbp]
\centering\includegraphics[width=.98\linewidth]{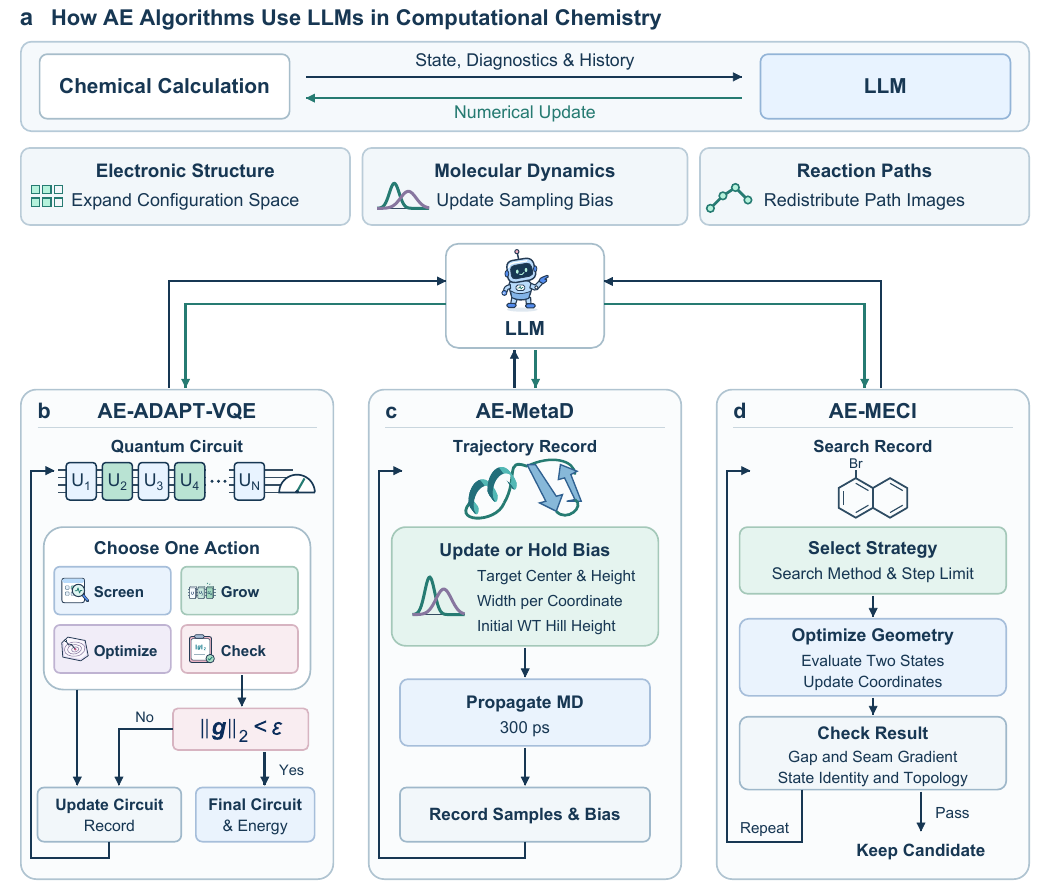}
\caption{\textbf{How AE algorithms use LLMs during a calculation.} (a) The LLM receives the current state, diagnostics, and calculation history. The examples below the arrows illustrate decisions that can be made during a molecular calculation. (b) AE-ADAPT-VQE selects one operation at a time. The circuit applies $N$ excitation unitaries $U_1,\ldots,U_N$ to a Hartree--Fock reference. Only a check of the full gradient norm can terminate the calculation at tolerance $\varepsilon$. (c) AE-MetaD adjusts the Gaussian bias or retains the accumulated potential for the next trajectory segment. The ribbon is schematic. (d) AE-MECI chooses a search method and step limit. The LLM checks the resulting geometry and electronic states before deciding whether to optimize again. The molecule shown is 1-bromonaphthalene.}
\label{fig:workflow}\end{figure}
% ===== end framework.tex =====
%
% ===== results-discussion.tex =====
\subsection{Adaptive Circuit Construction}
In the adaptive variational quantum eigensolver (ADAPT-VQE), measurements guide both the choice of excitations to add to a circuit and the optimization of their angles. We followed a calculation for a linear H$_6$ chain at 1.2~\AA. Starting from a Hartree--Fock determinant, GPT-6-Astra (Astra) made 57 decisions. In each screening step it measured the energy gradients for eight of 63 candidate excitation groups. It added 34 parameters in 18 steps and requested 19 optimizations. Three times it evaluated the norm of all 63 gradients to test whether it had fallen below 0.01~Ha (Figure~\siplotref{si:fig:1}).

Early in the calculation, Astra relaxed all angles after each addition. As the circuit grew from 9 to 34 parameters, Astra restricted 10 of the next 14 optimizations to the two newest angles. This choice limited the number of derivatives required at each optimizer step. The 10 optimizations of just the newest angles cost 770 equivalent energy evaluations (EE), compared with 6,799~EE for the 9 optimizations of all angles. Section~\ref{si:sec:1} illustrates how the set of angles varied with the measured gradients. Astra had no access to the FCI energy.

\begin{figure}[!htbp]
\centering\includegraphics[width=\linewidth]{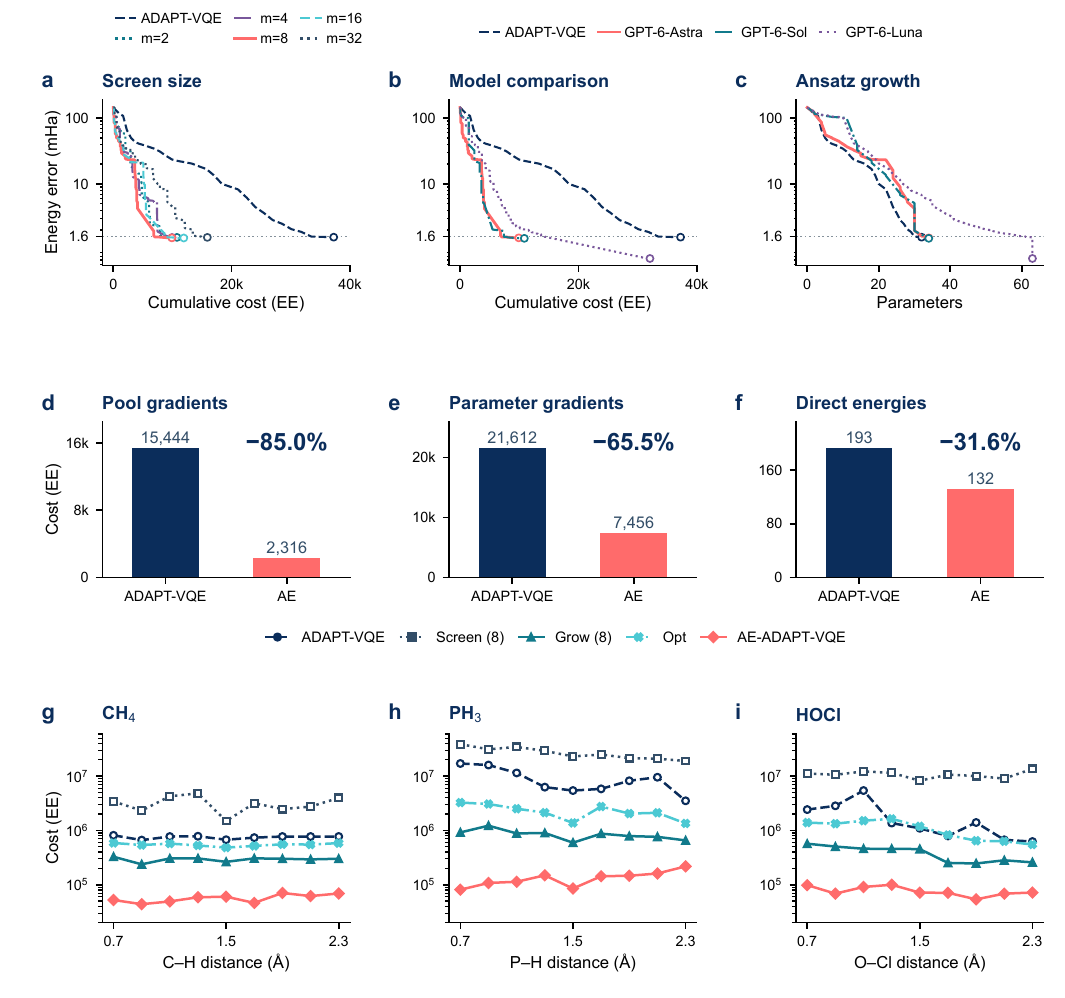}
\caption{\textbf{Measurement cost of adaptive circuit construction.} (a) Energy error relative to FCI for H$_6$ at 1.2~\AA\ as a function of cumulative equivalent energy evaluations (EE). Astra measures $m$ candidate gradients at a time. (b,c) ADAPT-VQE and three LLMs at $m=8$, compared at a given cost or circuit size. Open circles mark a full gradient norm below 0.01~Ha. Dotted lines indicate 1.6~mHa. (d--f) Measurement costs for ADAPT-VQE and AE-ADAPT-VQE with Astra ($m=8$). Percentages give the change within each category. (g--i) Cost to reach the gradient threshold for five methods (Section~\ref{sec:geometry}) at nine geometries each of CH$_4$, PH$_3$, and HOCl. Opt optimizes only the newest angle after each addition, except that it optimizes all angles after every fifth addition.}
\label{fig:h6}
\end{figure}

One EE represents one evaluation of the Hamiltonian expectation value. We used a four-shift rule to count the energy evaluations required for each derivative (Methods). Our reference was the original ADAPT-VQE algorithm.\cite{Grimsley2019} Each iteration begins by measuring all candidate gradients. Unless the gradient norm is below the threshold, ADAPT-VQE adds the excitation with the largest absolute gradient and reoptimizes all angles. This procedure required 37,249~EE for a 32-parameter circuit. Astra used 9,904~EE for 34 parameters, a reduction of 73.4\% in measurement cost. At a budget of 10,000~EE, ADAPT-VQE had completed only 13 additions and its energy error was 23.47~mHa. Astra had already reached its final error of 1.52~mHa (Figure~\siplotref{si:fig:4}).

Fewer measurements of derivatives with respect to circuit angles accounted for just over half the saving. The cost of pool derivatives fell by 13,128~EE, while that of parameter derivatives fell by 14,156~EE (Figure~\ref{fig:h6}d--f). Adding an excitation early can increase its cost if its angle is optimized repeatedly. Decreasing the screen size alone need not reduce this cost. With two candidates per screen, Astra spent fewer EE on pool derivatives than with eight, but the additional parameter derivatives more than offset that saving (Figure~\ref{fig:h6}a and Table~\ref{si:tab:1}). At the same screen size of eight, GPT-6-Luna reached the lowest energy error among the three models and used the most parameters (Figure~\ref{fig:h6}b,c). The balance between cost and accuracy varied even with the same operations available.

\subsection{Measurement Cost Across Molecular Geometries}\label{sec:geometry}
We next varied one C--H distance in CH$_4$, all three P--H distances in PH$_3$, and the O--Cl distance in HOCl. At each of the 27 geometries, all five methods in Figure~\ref{fig:h6} satisfied the full-pool gradient criterion. AE-ADAPT-VQE with Astra ($m=8$) used 88.5--99.5\% fewer EE than ADAPT-VQE, with a median reduction of 93.7\% (Figure~\ref{fig:h6}g--i). Its final circuit contained more parameters in 26 of the 27 comparisons. The saving persisted as the size of the operator pool grew from 63 in H$_6$ to as many as 513 in PH$_3$.

\begin{table}[!htbp]\centering
\caption{\textbf{Measurement cost and energy accuracy along three bond stretches.} Savings are medians [minimum, maximum] of the percentage reduction in EE for AE-ADAPT-VQE relative to each control at matched geometries. $\Delta N$ is the difference in parameter count between AE-ADAPT-VQE and ADAPT-VQE. At a fixed budget, we report the last result obtained without exceeding that budget. Each molecule contributes nine geometries.}
\label{tab:paired}
\small\setlength{\tabcolsep}{4pt}
\begin{tabular}{@{}lrrrr@{}}\toprule
 & CH$_4$ & PH$_3$ & HOCl & All \\ \midrule
\multicolumn{5}{@{}l}{\emph{When the full gradient norm fell below 0.01~Ha}}\\[1pt]
Saving vs.\ ADAPT-VQE (\%) & 92.5 [90.9, 93.7] & 98.3 [93.8, 99.5] & 93.5 [88.5, 98.3] & 93.7 [88.5, 99.5]\\
Saving vs.\ Grow (8) (\%) & 80.7 [76.6, 84.9] & 83.6 [66.7, 91.2] & 78.3 [71.8, 86.4] & 81.4 [66.7, 91.2]\\
Range of $\Delta N$ & $+1$ to $+4$ & $-8$ to $+10$ & $+1$ to $+10$ & $-8$ to $+10$\\
AE-ADAPT-VQE within 1.6~mHa of FCI & 8/9 & 9/9 & 9/9 & 26/27\\ \midrule
\multicolumn{5}{@{}l}{\emph{Within 1.6~mHa of FCI at a budget of 100,000~EE per geometry}}\\[1pt]
ADAPT-VQE & 0/9 & 0/9 & 0/9 & 0/27\\
Grow (8) & 3/9 & 7/9 & 9/9 & 19/27\\
AE-ADAPT-VQE & 8/9 & 9/9 & 9/9 & 26/27\\ \bottomrule
\end{tabular}
\end{table}

We compared Astra with three variants of ADAPT-VQE. Screen (8) measured eight candidate gradients before adding one excitation. Opt usually optimized only the newest angle and relaxed all angles every fifth addition. Grow (8) ranked all candidates and added eight excitations before optimizing the circuit. Grow (8) cost the least of these variants at every geometry. Even relative to Grow (8), the median reduction in cost with Astra was 81.4\% (Table~\ref{tab:paired}). Along the PH$_3$ stretch, Screen (8) produced a median of 460 parameters, compared with 243 for Astra. Reoptimizing all angles after each addition made Screen (8) the most expensive method on that stretch.

Batched growth, restricted pools, local energy fits, and Hessian recycling can all reduce the cost of ADAPT-VQE.\cite{BatchedADAPT,Anastasiou2024,Long2024,FeniouGGA,RamoaHR} Learned selection rules can also guide circuit construction.\cite{GNNSelection,ADAPTGQE,LiangShot,HyRLQAS,DreamQAS}

Astra chose a limit of three or five iterations in 2,580 of its 2,613 parameter optimizations. This preference for short optimizations led us to test two deterministic feedback rules under similar conditions. Each used its own measured gradients to decide when to add excitations, optimize circuit parameters, or check for convergence. For both rules, we limited each BFGS optimization to five iterations and set the optimizer tolerance to $10^{-3}$. We used the original Astra runs from Figure~\ref{fig:h6}g--i.

All three approaches reached a full gradient norm below 0.01~Ha at each of the 27 geometries. In total, Astra used 42.4\% fewer EE than the rule that initially measured eight candidate gradients. The saving was 47.7\% relative to the rule that initially measured the entire pool (Figure~\siplotref{si:fig:6}a and Table~\ref{si:tab:3}).

Most of the saving came from checking convergence less often. Each check requires measuring all candidate gradients still missing for the current wave function. Changing the wave function invalidates those measurements. Astra performed 123 full checks, compared with 478 for the rule that started with eight gradients and 689 for the rule that started with the entire pool. Against the first rule, Astra spent 52,664~EE more on screening but saved 1,298,656~EE on full checks. Pool measurements accounted for 70.1\% of the net saving against the first rule and 94.8\% against the second.

\subsection{Gradient Convergence and Energy Accuracy}
At 100,000~EE per geometry, 26 of the 27 Astra energies were within 1.6~mHa of FCI, compared with 19 for Grow (8) and none for ADAPT-VQE (Table~\ref{tab:paired}). At 1,000,000~EE, Grow (8) and ADAPT-VQE reached this accuracy at all 27 geometries and Astra at 26 (Figure~\siplotref{si:fig:4}). Both rules with the five-iteration limit reached it at every geometry within 100,000~EE. At this budget, Astra and both rules also reproduced all 108 energy differences between pairs of points on the same scan to within 1.6~mHa. These differences share the same 27 geometries.

The LLM must decide when to measure the full gradient norm without knowing the FCI error. Within 100,000~EE, Astra met both the energy and gradient criteria at 19 geometries, compared with 12 for the rule that initially measured eight gradients and 10 for the rule that measured all of them (Figure~\siplotref{si:fig:6}b). In PH$_3$, all nine Astra energies met the accuracy target, although only two circuits had passed the gradient check. The reverse occurred in CH$_4$ at a C--H distance of 2.3~\AA. AE-ADAPT-VQE passed the check with an error of 1.625~mHa, compared with 1.550~mHa for ADAPT-VQE at convergence (Figure~\siplotref{si:fig:3}). Astra had the larger final energy error in 23 of 27 comparisons with ADAPT-VQE, although the largest difference was only 0.166~mHa. The gradient norm probes first-order changes along the available excitation directions.\cite{Grimsley2023,Shkolnikov,SymmetryBreaking} It places no general bound on the residual energy error (Figure~\siplotref{si:fig:2}).

We repeated the Astra calculation twice at each of six preselected scan points (Figure~\siplotref{si:fig:7} and Table~\ref{si:tab:4}). Across the six points, the two repeats saved 40.4--44.8\% of the EE the two rules needed to reach gradient convergence with the five-iteration limit. The magnitude depended strongly on stretched PH$_3$. In a post hoc analysis omitting both PH$_3$ geometries, the savings against the rule that initially measured eight gradients fell to 2.6\% and 7.3\%. At 100,000~EE per point, the two repeats met both criteria at three and four geometries, compared with four and three for the rules. All three Astra runs narrowly missed the energy target for stretched CH$_4$. Neither repeat outperformed both rules on the two criteria together.

In H$_6$ at 1.2~\AA, the rule that initially measured all gradients used only 7,706~EE with the five-iteration limit, fewer than any of the three Astra runs (Table~\ref{si:tab:4}). In a separate test with noise confined to the optimizer, all three methods tested at this geometry passed the gradient check with errors of 1.531--1.546~mHa (Figure~\siplotref{si:fig:5} and Table~\ref{si:tab:2}). Astra required more joint energy and gradient evaluations than Grow (8) (717 vs 299), but optimized fewer angles per evaluation on average (8.4 vs 42.9). Astra used 45,489~EE, Grow (8) 95,044, and ADAPT-VQE 175,814. Parameter derivatives accounted for 98.3\% of the difference between Astra and Grow~(8). Counting joint evaluations without considering how many derivatives each required would reverse the cost ranking.

The noise test used one trajectory per policy. On quantum hardware the cost of resolving small gradients\cite{McClean2018_BP,Wang2021_noise_BP} also depends on which observables can be measured together.\cite{Huggins2021,AnastasiouMeasure,Nykanen} EE excludes hardware sampling overhead and classical inference.

\subsection{Free Energies and Conformer Sampling}
Astra and adaptive-width well-tempered metadynamics (WT-MetaD) both sampled the C7eq and C7ax conformations of alanine dipeptide by 0.6~ns (Figure~\ref{fig:md}a,b). Their 6~ns estimates of the free-energy difference exceeded the independent reference of 1.996~kcal/mol by 0.505 and 1.567~kcal/mol, respectively. Fixed-width WT-MetaD overestimated the difference by 1.667~kcal/mol.

\begin{figure}[!htb]
\centering\includegraphics[width=.97\linewidth]{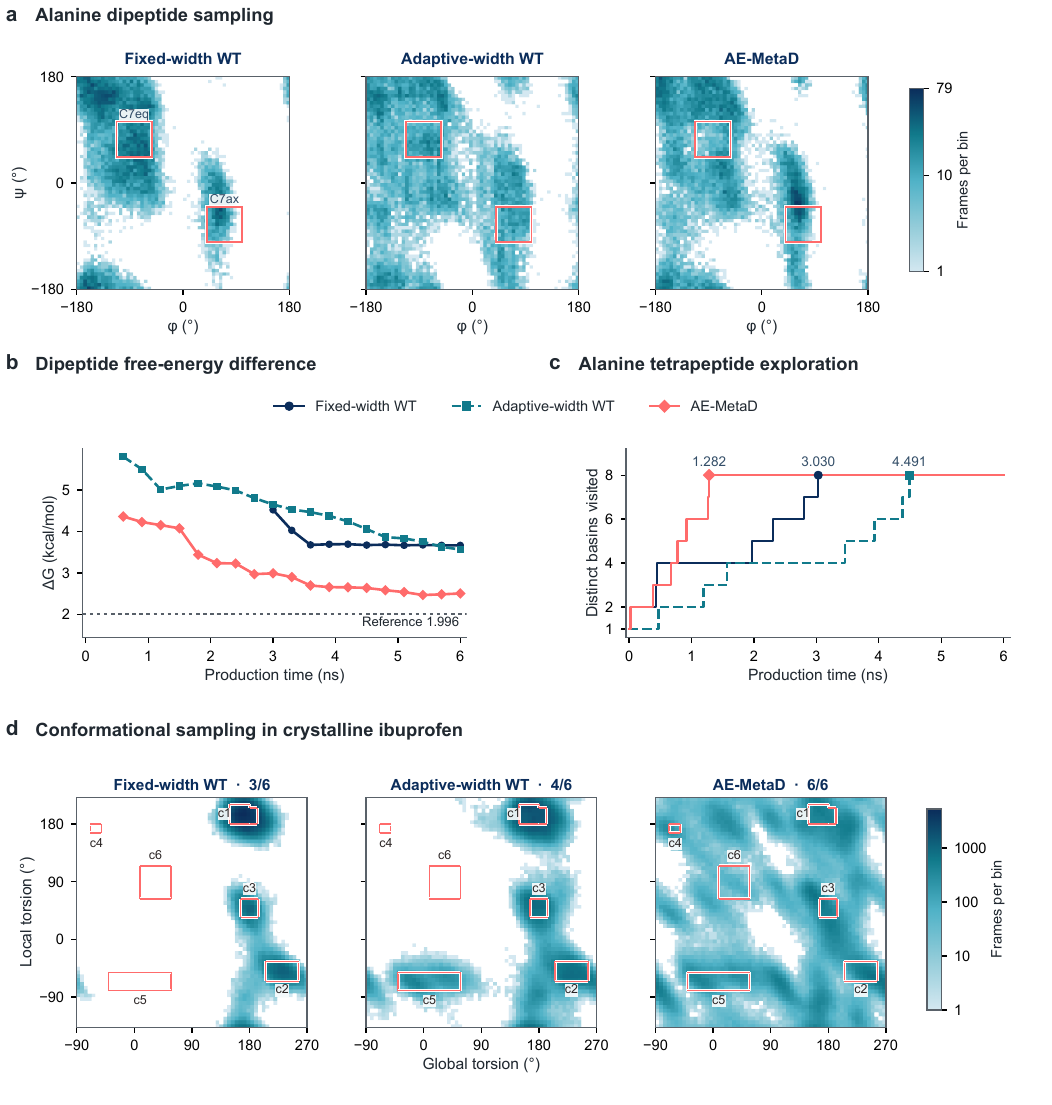}
\caption{\textbf{Free energies and conformer discovery in matched 6~ns simulations.} Each method contributes one trajectory per system. AE-MetaD used Astra. Separate repeats appear in Figures~\siplotref{si:fig:12}--\siplotref{si:fig:14}. (a) Alanine dipeptide backbone torsions in 18,000 frames collected under fixed biases. Outlines mark the regions used to count visits to C7eq and C7ax (the basin cores). (b) Cumulative reweighted estimates of $G(\mathrm{C7ax})-G(\mathrm{C7eq})$ at 0.3~ns intervals, beginning when both cores contributed samples. The dashed line gives the independent reference. (c) Number of distinct basins visited by alanine tetrapeptide. Symbols mark the first observation of all eight basins. (d) Global and local torsions in 300,001 frames of a tagged ibuprofen molecule in the crystal. The outlines define the six regions used to count conformer visits. Colors in (a) and (d) show raw counts per $6^\circ\times6^\circ$ bin on a shared logarithmic scale within each panel. Empty bins are white.}
\label{fig:md}
\end{figure}

The Astra trajectory contained more frames in C7ax than in C7eq, 1,028 versus 817. These counts reflect the bias that drove the molecule between the two regions. Reweighting the intervals of constant bias gave a C7ax/C7eq population ratio of only 0.015, or 43\% of the reference value of 0.035. The reweighted ratios as fractions of the reference were 7\% for adaptive-width and 6\% for fixed-width WT-MetaD.

At 0.3~ns, Astra placed a Gaussian at a previously sampled configuration in C7eq. Of the next 900 collected frames, 448 lay in C7ax and none in C7eq. At 0.6~ns Astra moved its target to C7ax. The next 180~ps sampling interval included frames from both cores (Figure~\siplotref{si:fig:10}). Later, Astra left the bias unchanged for six consecutive cycles. Over those 1.8~ns the cumulative free-energy difference moved from 2.65 to 2.48~kcal/mol. Further sampling alone could therefore change the estimate substantially. With the same initial coordinates and velocities (Figure~\siplotref{si:fig:9}), GPT-6-Sol and GPT-6-Luna gave 6~ns errors of 1.163 and 2.134~kcal/mol, respectively (Figure~\siplotref{si:fig:8}).

The free-energy surface reveals where the population estimates diverged. We compared the trajectories in Figure~\ref{fig:md}a with an independent reference for the free energy as a function of the two torsion angles.\cite{Ala4Explore,StrandTT2026} By 3.6~ns all three methods had at least five effective samples in each of the 80 reference bins. At 6~ns, both WT-MetaD surfaces placed the C7ax region too high in free energy relative to C7eq. The discrepancy was smaller with Astra. Over the 80 bins, the root-mean-square (RMS) deviations after alignment were 0.177, 0.621, and 0.651~kcal/mol for Astra, adaptive-width WT-MetaD, and fixed-width WT-MetaD, respectively (Figure~\siplotref{si:fig:11}).

We ran each method six more times from the same state, matching Langevin noise across methods within each set. The mean absolute error in $\Delta G$ was 0.712~kcal/mol for Astra, 1.417 for adaptive-width WT-MetaD, and 1.686 for fixed-width WT-MetaD (Figure~\siplotref{si:fig:12} and Table~\ref{si:tab:8}). Astra gave smaller errors than adaptive-width WT-MetaD in all six sets and fixed-width WT-MetaD in five. Yet Astra overestimated $\Delta G$ in every repeat and came within 0.5~kcal/mol of the reference only once. All three methods again sampled all 80 bins, with mean surface RMS errors of 0.267, 0.561, and 0.687~kcal/mol, respectively. Even at equal coverage, the estimated populations differed.

To test the deposition schedule, we used a density rule that placed the extra Gaussian at the sampled point nearest the center of the most populated $30^\circ\times30^\circ$ torsion bin. With fixed widths and heights, the rule gave a mean absolute error of 2.183~kcal/mol. We then ran new simulations using the widths, heights and pauses recorded in each Astra simulation. The rule still chose centers from its own trajectory. The mean absolute error fell to 0.770~kcal/mol (Figure~\siplotref{si:fig:13} and Table~\ref{si:tab:9}). The schedule varied markedly over time. Across the six runs, Astra added bias in 52 of 60 cycles during the first 3~ns and in only 21 of 60 thereafter. Each procedure gave the smaller error in three of the six sets. The recorded schedule therefore reproduced much of the improvement with the same rule for placing centers. Generating such a schedule during a new simulation remains a separate problem.

\FloatBarrier
For alanine tetrapeptide and crystalline ibuprofen, we measured how long it took to visit each conformation. In Figure~\ref{fig:md}c, the last of eight tetrapeptide basins appeared at 1.282~ns with Astra, 3.030~ns with fixed widths, and 4.491~ns with adaptive widths (Table~\ref{si:tab:6}). In the crystal, local rotation of the tagged molecule gave access to c1--c3, whereas reaching c4--c6 also required a change in the global torsion.\cite{IbuprofenMFI} Astra reached c5 at 0.386~ns and visited all six cores within 1.52~ns. Adaptive-width WT-MetaD reached c5 at 5.124~ns, and fixed-width WT-MetaD visited only c1--c3 during the 6~ns run (Figure~\ref{fig:md}d and Table~\ref{si:tab:7}).

In three further runs per method, Astra visited all eight tetrapeptide basins in 1.224--1.579~ns, earlier than both WT controls in every set. It reached all six crystal cores in 0.959--1.034~ns, whereas neither WT control reached all six within 6~ns (Figure~\siplotref{si:fig:14} and Table~\ref{si:tab:10}). No new crystal trajectory remained in any one of c4--c6 for 5~ps continuously. These brief visits establish the extent of exploration under bias and give little information about unbiased residence times.

In Figure~\ref{fig:md}, Astra paused deposition in 14 of the last 15 tetrapeptide cycles but chose the maximum Gaussian heights throughout the crystal simulation (Section~\ref{si:sec:2.3}). Across the three crystal repeats, the mean sum of the deposited Gaussian coefficients was 2.63 times that of adaptive-width WT-MetaD and 1.90 times that of fixed-width WT-MetaD. We also compared two ways to place the Gaussian centers at fixed widths and nominal heights. With the first 300~ps shared, all six cores appeared after 1.019~ns on average with Astra and 1.045~ns with the density rule. The order reversed in one of three pairs (Figure~\siplotref{si:fig:14}c). The effect of center selection alone remains uncertain.
\space% ===== end results-discussion.tex =====
%
% ===== meci-results.tex =====
\subsection{Conical Intersection Searches}
An accessible intersection between electronic states can open a pathway for nonradiative decay. A search for a minimum-energy conical intersection (MECI) must bring the states close to degeneracy and minimize the energy along the intersection seam (Figure~\ref{fig:meci}a). A penalty function adds a gap-dependent term to the mean energy of the two states.\cite{LevinePenalty} A branching-plane method treats the directions that lift the degeneracy separately from motion along the seam.\cite{MaedaBP} Either approach can reduce the gap while leaving a substantial gradient along the seam.

For each molecule, AE-MECI uses Opus 5.5 to choose a search method, prepare the input and run a geometry optimization (Figure~\ref{fig:meci}b). The optimizer updates the nuclear coordinates. Opus 5.5 then inspects the electronic states, energy gap, seam gradient and molecular connectivity. It can keep the geometry as a candidate or run another optimization. For example, it can change the penalty weight, adjust the step limit, choose a different starting geometry or switch to the branching-plane method.

\begin{figure}[!htb]\centering\includegraphics[width=.96\linewidth]{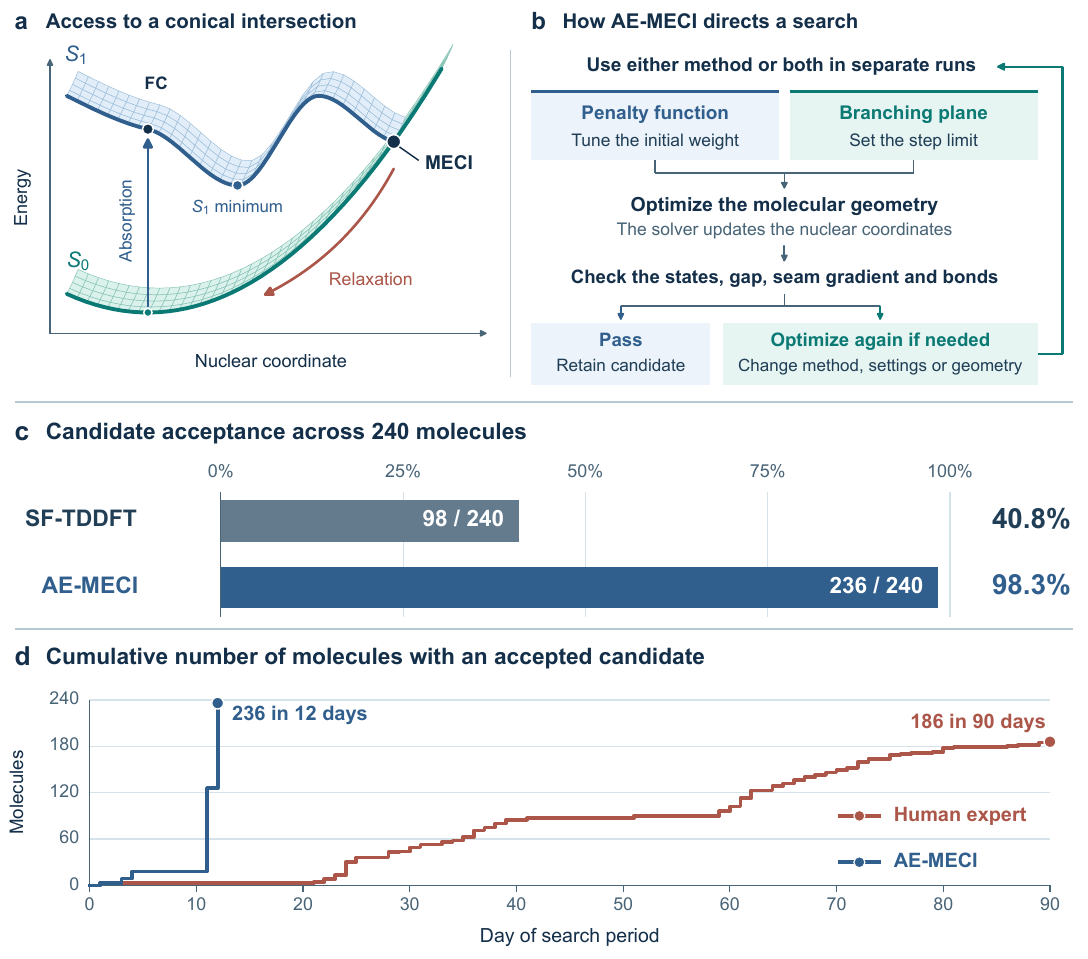}
\caption{\textbf{Conical intersection searches for 240 molecules.} (a) Schematic excitation to the Franck--Condon (FC) point and relaxation on $S_0$. (b) The LLM can use either method alone or both in separate optimizations of one molecule. (c) For SF-TDDFT, Q-Chem ran one geometry optimization per molecule with its default penalty function. In AE-MECI, Opus 5.5 directed one or more SF-TDA optimizations per molecule. (d) We counted each molecule with an accepted candidate once per search period. The red curve uses the expert's gap calculation dates in the main period. The blue curve uses the last recorded end date of each successful AE-MECI search in both batches.}
\label{fig:meci}\end{figure}

We compared two search protocols on 240 molecules from Zhang et al.\cite{ZhangAIE} For each molecule, Q-Chem ran one geometry optimization with the default penalty function and full spin-flip time-dependent density functional theory (SF-TDDFT). Q-Chem automatically increased the penalty weight during 119 of these optimizations. Of the 240 optimizations, 106 converged and 98 yielded candidates that passed manual review (40.8\%, Figure~\ref{fig:meci}c).

AE-MECI could run additional optimizations and used the spin-flip Tamm--Dancoff approximation (SF-TDA). It found candidates meeting the benchmark criteria for 236 molecules (98.3\%). The protocols differ in the electronic structure method, acceptance criteria and number of optimizations allowed. We therefore cannot attribute the difference in acceptance rates solely to decisions made by the LLM.

The expert ran additional optimizations for 158 molecules. Across 583 calculations, the number of molecules with an accepted candidate rose from 98 to 235. In the main search period, the cumulative count reached 102 in 60 days and 186 in 90 days (Figure~\ref{fig:meci}d). The other 49 gap records fall outside this period.

AE-MECI ran two batches of parallel searches. The first accounted for 18 molecules by day~4. The second added 108 on day~11 and 110 on day~12, bringing the total to 236 in 12 days. The dates reflect different events, schedules and computing resources, so the curves cannot establish a speedup.

\FloatBarrier
For 4-CHO-Pyr (C16), the LLM ran three branching-plane and two penalty optimizations. A branching-plane optimization gave the smallest gap (0.13~meV). This result met the 27.21~meV limit, yet its root-mean-square (RMS) seam gradient was 15 times the allowed value. A penalty search gave a larger gap of 3.19~meV but an RMS seam gradient of $1.52\times10^{-4}$~Ha/bohr, satisfying both criteria (Figures~\siplotref{si:fig:15} and \siplotref{si:fig:16}).

The benchmark classified 223 of the 236 AE-MECI candidates as spin-contaminated (Table~\ref{si:tab:13}). All 217 candidates with numerical values for both the gap and the seam gradient met both limits. Only nine also had $\langle S^2\rangle<0.5$ for both states (Table~\ref{si:tab:14}). For C16, one state had $\langle S^2\rangle=1.17$.

For two spin-contaminated candidates, state-averaged complete active space self-consistent field (SA-CASSCF) calculations gave singlet gaps well above 27.21~meV. With six electrons in six orbitals and eight in eight, respectively, the gaps were 199 and 219~meV for C16 and 885 and 942~meV for 2,4-NCH$_3$-Pyr (C12, Figure~\siplotref{si:fig:17} and Table~\ref{si:tab:15}). Establishing a singlet MECI requires verifying the state assignments and confirming a minimum along the seam.
\space% ===== end meci-results.tex =====
%
% ===== conclusions.tex =====
\section{Conclusions}
AE algorithms make LLM inference available as a computational resource throughout a molecular calculation. The LLM uses intermediate results to decide what to compute next, while numerical routines evaluate energies and gradients or propagate molecular trajectories.

For molecular ground states, checking gradient convergence can remain costly even after the energy has reached the target accuracy. At the same gradient threshold, AE-ADAPT-VQE used a median of 93.7\% fewer equivalent energy evaluations than ADAPT-VQE across 27 geometries. Limiting each parameter optimization to five iterations and relaxing its tolerance substantially reduced the cost of both gradient-based rules. Astra still used fewer evaluations in total than either rule, largely because it checked the full gradient norm less often. The savings varied with molecular geometry. Estimates of the total cost on quantum hardware must also account for inference and the sampling needed to resolve small gradients.

In metadynamics, the timing and magnitude of bias deposition affected the estimated conformer populations. For alanine dipeptide, a simple rule for choosing Gaussian centers reproduced much of the improvement in the free-energy estimate when given the widths, heights and pauses recorded by Astra. In all three repeats, AE-MetaD visited all eight alanine tetrapeptide basins earlier than either WT-MetaD control. In crystalline ibuprofen, AE-MetaD visited all six monitored conformations in every repeat. Neither control did so within 6~ns.

After inspecting the energy gap and the gradient along the crossing seam, AE-MECI could change methods or adjust parameters for another optimization. For 4-CHO-Pyr, the geometry with the smallest gap had a seam gradient 15 times the allowed value. Independent singlet calculations at two accepted geometries gave gaps well above the benchmark limit. Photochemical interpretation requires verifying the electronic states and confirming a minimum along the seam.

Calling an LLM adds latency and monetary cost. The delay from a single call may be small compared with the time needed for a geometry optimization, but delays can accumulate over hundreds of calls. At standard GPT-6-Astra prices,\cite{AstraPrice} we estimate that inference cost \$0.68--\$0.73 per 6~ns alanine dipeptide trajectory and \$103--\$313 per molecular geometry in the ADAPT-VQE scans. AE-MetaD reduced the mean free-energy error at fixed simulation length, whereas AE-ADAPT-VQE reduced the number of energy evaluations needed to reach the gradient threshold.

The trade-off could be particularly favorable on quantum hardware. IBM lists pay-as-you-go access starting at \$96 per minute of quantum processor time.\cite{ibmquantum2026} At that rate, the median inference cost of \$191 per geometry would be offset by saving about two minutes of processor time. Our noiseless simulations do not establish how much processor time the reduction in evaluations would save. Although the most capable models can be expensive, the price of inference at a given level of benchmark performance has fallen by a factor of five to ten per year in several domains. The rate varies across tasks.\cite{gundlach2025price,cottier2025epoch} Decisions that are too costly to delegate today may become affordable within a few years.

Treating LLM inference as a computational resource during execution changes what an algorithm designer can assume is available. Chemists have traditionally encoded much of their judgment in heuristics and default thresholds so that a calculation can proceed without frequent expert intervention. An LLM can bring that knowledge to bear on intermediate results, potentially at every iteration. How often to consult it depends on how quickly new evidence accumulates and how much work a change of strategy can save.

We envision three features of an AI-native algorithm. First, it makes explicit where a choice arises and which operations are available. Second, it presents the current state and relevant history in a form that allows the LLM to assess those choices. Third, it tests the proposed action against physical and numerical criteria and falls back on a conventional rule if the test fails. The chemist must also specify how to assess the final result, as the singlet gaps illustrate. As inference becomes cheaper, designers may shift more decisions from fixed heuristics to judgments made during execution. Much as inexpensive floating-point arithmetic changed which numerical methods were practical, access to reasoning during a calculation could reshape algorithm design across computational chemistry.
\space% ===== end conclusions.tex =====
%
% ===== computational-details.tex =====
\section{Methods}
\subsection{Ansatz Gradients and Convergence}
We constructed each trial wave function from a restricted Hartree--Fock (RHF) determinant $|\Phi_0\rangle$ and a pool $\mathcal P$ of spin-complemented single and double excitations from occupied to virtual orbitals. A pool entry $j$ specifies an ordered product $U_j(\theta)$ of $r_j$ elementary excitation unitaries with a shared angle $\theta$. Appending $N$ entries gives $|\psi\rangle=U_{j_N}(\theta_N)\cdots U_{j_1}(\theta_1)|\Phi_0\rangle$. A given entry can recur with a new angle. The order of the factors affects the finite product representation of the unitary coupled-cluster wave function.\cite{Taube2006,Romero2018,Lee2018JCTC,Evangelista2019,Grimsley2020} We used the same pool for all methods at each geometry because the choice of generators and the symmetries imposed on individual gates can affect circuit size.\cite{QubitADAPT,QEBADAPT,Yordanov2020,Arrazola2022,Anselmetti}

There are two sets of derivatives. The pool gradient for candidate $j$ measures the initial slope on appending a new unitary to the current state,\cite{Grimsley2019}
\begin{equation}
g_j(\psi)=\left.\frac{\partial}{\partial\alpha}
  \langle\psi|U_j^\dagger(\alpha)H U_j(\alpha)|\psi\rangle\right|_{\alpha=0}.
\label{eq:candidate}
\end{equation}
Here $H$ is the molecular Hamiltonian. We ranked additions by $|g_j|$. Parameter optimization used $\partial E/\partial\theta_k$ for angles already at positions $k$ in the circuit. A derivative at an earlier position need not equal the pool derivative for the same excitation at the end of the circuit.

The stopping criterion used the Euclidean norm of all pool derivatives evaluated at one state,
\begin{equation}
G(\psi)=\left(\sum_{j\in\mathcal P}|g_j(\psi)|^2\right)^{1/2}<\varepsilon .
\label{eq:stop}
\end{equation}
We set $\varepsilon=0.01~\Ha$ except in the tolerance study (Figure~\siplotref{si:fig:2}). A partial norm at or above $\varepsilon$ rules out convergence. A partial norm below $\varepsilon$ leaves the test undecided until the remaining components are measured.

\subsection{Molecules and Bond Coordinates}
All VQE calculations used neutral molecules and the full set of electrons and spatial orbitals in the STO-3G basis. We obtained RHF orbitals with PySCF\cite{PySCF} and simulated the quantum circuits in a sector of fixed particle number.\cite{TenCirChem} The reference was FCI at each geometry with the same basis and $M_S=0$. We report absolute energy errors relative to this reference and use 1.6~mHa as the accuracy target. Table~\ref{tab:systems} gives the dimensions of the FCI spaces and the corresponding Jordan--Wigner registers. A different encoding or compilation would affect the mapping to hardware.\cite{BravyiKitaev2002,Seeley2012}

\begin{table}[!htbp]\centering
\caption{\textbf{Electronic-structure calculations.} Determinants span the $M_S=0$ reference sector. Qubit counts assume one qubit per spin orbital before symmetry reduction. Each pool entry contributes one variational parameter when appended.}
\label{tab:systems}
\begin{tabular}{@{}lrrrrr@{}}\toprule
Molecule & Electrons & Spatial orbitals & Determinants & Qubits & Pool entries\\ \midrule
H$_6$  & 6  & 6  & 400      & 12 & 63\\
CH$_4$ & 10 & 9  & 15,876 & 18 & 290\\
PH$_3$ & 18 & 12 & 48,400 & 24 & 513\\
HOCl   & 26 & 15 & 11,025 & 30 & 455\\ \bottomrule
\end{tabular}
\end{table}

The linear H$_6$ chain had a uniform nearest-neighbor spacing of 1.2~\AA\ in the main comparison. Each bond scan covered 0.7--2.3~\AA\ in increments of 0.2~\AA. In tetrahedral CH$_4$ we varied one C--H distance and kept the other three at 1.087~\AA. In PH$_3$ we varied all three P--H distances together at a fixed angle of $93.3^\circ$. In HOCl we varied O--Cl while holding O--H at 0.973~\AA\ and the H--O--Cl angle at $102.45^\circ$. Each geometry started from its own RHF determinant.

\subsection{Choosing Excitations and Optimizing Angles}
We asked the LLM to reach the gradient threshold while limiting both the final parameter count and the cumulative cost of measurements. The instructions assigned no numerical weights to these objectives. Each model call received the current energy, ordered excitations and angles, the candidate list with orbital indices and energy gaps, and the most recent measured gradient for each sampled candidate. The model also saw which gradients applied to the current circuit, their partial norm, the cost of measuring the rest, the cost to date and up to eight previous actions. Neither the FCI reference nor an energy-error target entered these decisions.

The LLM chose one of four operations. \emph{Screen} measured gradients for $m$ candidates chosen by the LLM. Measurements accumulated while the circuit state remained unchanged. \emph{Grow} added excitations using gradients of the current circuit, including those measured during a convergence test. The LLM requested a batch size and chose either descending $|g_j|$ or the same ranking restricted to excitations that share no orbitals within the batch.\cite{Anastasiou2024} We skipped the last addition and broke ties by pool index. New parameters started at zero, at angles specified by the LLM, or at $-g_j/[2\max(|\Delta_j|,0.1)]$ clipped to $[-0.2,0.2]$, with orbital-energy gap $\Delta_j$ in atomic units. Grow held previous angles fixed and evaluated the new energy once.

\emph{Optimize} applied the Broyden--Fletcher--Goldfarb--Shanno (BFGS) algorithm to the latest batch, the last 8 or 16 angles, or all parameters. The available iteration limits were 3, 5, 10, 15, and 30, and gradient tolerances were $10^{-3}$, $10^{-5}$, and $10^{-6}$. The optimizer retained the point with the lowest observed energy in that optimization and reused a compatible block of the approximate inverse Hessian.\cite{RamoaHR} \emph{Check} evaluated any missing pool components and applied eq~\eqref{eq:stop}. The LLM chose when to request the check. We imposed no parameter cap.

ADAPT-VQE evaluated all pool gradients at each iteration. If $G\geq\varepsilon$, it appended the eligible excitation with the largest $|g_j|$, set its angle to zero and reoptimized all angles. Screen (8) screened eight candidates in cyclic order, added one from that subset, and relaxed all parameters. A subset norm below tolerance triggered evaluation of the remaining gradients for the stopping test. Grow (8) added eight excitations at zero angles from a single full ranking before global optimization. Opt used full screening and single additions but optimized only the new angle except at every fifth addition, when it relaxed all parameters. All four methods used BFGS with up to 15 iterations and a tolerance of $10^{-6}$.

For H$_6$, we varied $m$ over 2, 4, 8, 16, and 32 with Astra and compared Astra, GPT-6-Sol, and GPT-6-Luna at $m=8$. The bond scans used Astra with $m=8$. We kept model weights fixed and used the high reasoning effort setting. Figure~\ref{fig:h6} shows one run per condition. We verified saved states before resuming interrupted runs and independently checked costs, final energies and gradient norms.

Two deterministic feedback rules used the same four operations and initialized new angles using the measured gradient and orbital gap. The rule starting with an eight-candidate screen added up to four excitations at a time. The rule starting with a full check added up to two. Both adjusted which angles to optimize and for how many iterations (Section~\ref{si:sec:1.5}). After inspecting part of the scans, we reran both rules with at most five BFGS iterations and a tolerance of $10^{-3}$ throughout. We separately repeated the full Astra procedure twice at two preselected distances per molecule and at 1.2~\AA\ in H$_6$ (Section~\ref{si:sec:1.6}).

For the separate H$_6$ perturbation test we applied independent zero-mean Gaussian noise to BFGS energies and active derivatives, with standard deviations of $10^{-3}$~Ha and $10^{-3}$~Ha/rad, respectively. Pool gradients and the energies compared with FCI remained unperturbed (Figure~\siplotref{si:fig:5}).

\subsection{Measurement Cost}
We used a common four-shift convention for differentiating excitation gates.\cite{Kottmann,Izmaylov,Wierichs} For each derivative with respect to an angle shared by $r_j$ elementary excitations, we charged $4r_j$ EE. With $N_E$ direct energy evaluations, the cumulative cost was
\begin{equation}
\EE=N_E+4\sum_{\text{pool derivatives }j}r_j+
              4\sum_{\text{parameter derivatives }k}r_{j_k}.
\label{eq:cost}
\end{equation}
Both sums count repeated requests. A joint evaluation of the energy and derivatives for active angles $\mathcal A$ cost $1+4\sum_{k\in\mathcal A}r_{j_k}$ EE. We included initialization, line searches, and the first successful full-pool check. Measurements reused at the same state incurred no second charge. For each budget, we used the last result available before exceeding it. Converged calculations retained their final results. EE counts exclude classical model inference. Converting them into hardware sampling costs would require a measurement protocol and observable variances.\cite{Gonthier2022,Huggins2021,AnastasiouMeasure,Nykanen}

\subsection{Metadynamics Bias Updates}
We ran each system for 6~ns at 300~K with a 2~fs time step. Within a comparison the methods started from identical coordinates and velocities. Fixed-width WT-MetaD deposits Gaussians at the current collective variables and attenuates their height as bias accumulates.\cite{BarducciWT} Adaptive-width WT-MetaD adjusts the widths using local diffusion.\cite{AdaptiveGaussians} In AE-MetaD, the model received sampled torsions, measures of basin occupancy, and information about the accumulated bias at the start of each 300~ps cycle. It could place a Gaussian at a previously visited configuration and choose the widths for each coordinate and the initial height of regular well-tempered deposits. The height ranges were 0--1.5~kcal/mol for the targeted deposit and 0--0.6~kcal/mol for the initial height of regular deposits. Setting both heights to zero preserved the existing bias without adding to it. Each trajectory required 20 such decisions. The LLM had no access to reference free energies.

For alanine dipeptide in vacuum, we biased the backbone torsions $(\phi,\psi)$. All methods used 100~ps of bias construction per cycle followed by 20~ps of equilibration and 180~ps of sampling at fixed bias. We combined the 900 frames per cycle using the multistate Bennett acceptance ratio estimator.\cite{ShirtsMBAR} We calculated $\Delta G=-RT\ln[P(\mathrm{C7ax})/P(\mathrm{C7eq})]$ from the reweighted populations of square cores extending $\pm30^\circ$ along both axes about $(70^\circ,-70^\circ)$ for C7ax and $(-83^\circ,74^\circ)$ for C7eq. An independent temperature replica-exchange umbrella calculation gave 1.996~kcal/mol at 300~K. Figure~\siplotref{si:fig:9} shows the common starting structure after 20~ps of unbiased equilibration. Section~\ref{si:sec:2} describes the rule for placing a Gaussian in the most populated bin, the instructions given to the LLM, and both reference calculations.

For alanine tetrapeptide in vacuum, we biased the three backbone $\phi$ angles for the first 100~ps of each cycle and held the resulting potential fixed for 200~ps. We assigned each angle to one of two ranges and changed its label only when it entered the other range.\cite{Ala4Explore} We classified the eight possible combinations every 1~ps. Both peptides used Amber99SB and Langevin dynamics in OpenMM.

For crystalline ibuprofen we used the published periodic cell of 320 molecules and followed the global and local torsions of a tagged molecule initially in c1.\cite{IbuprofenMFI} GROMACS and PLUMED propagated the system at 300~K and 1~bar with a 2~ps interval between scheduled Gaussian deposits. We tested for entry into each of six cores every ten steps. We measured first visits under bias. All runs continued for the full 6~ns.

In addition to Figure~\ref{fig:md}, we ran each method six times for alanine dipeptide and three times each for the tetrapeptide and crystal (Sections~\ref{si:sec:2.5}--\ref{si:sec:2.7}). The dipeptide repeats used the coordinates and velocities in Figure~\siplotref{si:fig:9}. We averaged absolute errors over trajectories and resampled complete pairs to estimate the variation in their differences. In additional peptide simulations, we copied widths, heights or both from completed Astra runs and chose centers from each new trajectory. For the crystal we fixed both widths at $35^\circ$ and the nominal target and regular heights at 1.5 and 0.6~kcal/mol, respectively, in the comparison of center choices. Each pair in Figure~\siplotref{si:fig:14}c shared the same coordinates, velocities and accumulated bias at 300~ps.
\space% ===== end computational-details.tex =====
%
% ===== meci-methods.tex =====
\subsection{Conical Intersection Benchmark}
We retained the 240 molecules for which Q-Chem 5.3 began with the default penalty function and excluded two that began with the branching-plane method. Figure~\ref{fig:meci}c uses the expert's first optimization per molecule. Figure~\ref{fig:meci}d includes repeat optimizations and counts each molecule with an accepted candidate once within each search period (Section~\ref{si:sec:3}).

Q-Chem used full SF-TDDFT and AE-MECI used collinear SF-TDA in GPU4PySCF. Both used $\omega$B97X-D/def2-SVP. AE-MECI kept the range-separation parameter fixed for each molecule. We counted a molecule as successful if any optimization met the criteria for state identity, electronic structure settings, connectivity, energy gap ($10^{-3}$~Ha) and RMS seam gradient ($3\times10^{-4}$~Ha/bohr). We counted candidates with the required records of execution separately (Tables~\ref{si:tab:11}--\ref{si:tab:13}).

We checked both limits against the available numerical records and applied an additional screen of $\langle S^2\rangle<0.5$ for both states (Table~\ref{si:tab:14}). For C12 and C16, we used PySCF\cite{PySCF} with def2-SVP to compute vertical singlet gaps at the starting and final geometries. We performed complete active space configuration interaction followed by SA-CASSCF with equal weights for the two states. The active spaces comprised three occupied and three virtual RHF frontier orbitals or four of each (Section~\ref{si:sec:3.2}). These checks left the archived counts unchanged.

\subsection{Inference Costs}
We summed the recorded token counts for each completed calculation. The three AE-ADAPT-VQE bond scans required 7,851 calls across 27 geometries (197--406 per geometry). The six AE-MetaD repeats for alanine dipeptide required 120 calls (20 per trajectory). We counted each decision on the reported trajectory once, including steps restored after an interruption and excluding abandoned attempts. We applied standard GPT-6-Astra rates of \$10 per million input tokens, \$1 per million cached input tokens and \$50 per million output tokens, including reasoning tokens.\cite{AstraPrice} The estimates reflect list prices for inference alone and exclude the numerical calculations. The AE-MECI records contained nonzero token counts for 222 of 240 molecules but combined input, output and cache traffic. We therefore omitted AE-MECI from the dollar estimates.
\space% ===== end meci-methods.tex =====

\section*{Supporting Information}
\addcontentsline{toc}{section}{Supporting Information}
The \hyperref[si:start]{Supporting Information} follows the references. It includes
\hyperref[si:sec:1]{circuit construction and measurement costs},
\hyperref[si:sec:2]{metadynamics protocols and sampling controls}, and
\hyperref[si:sec:3]{conical intersection searches and electronic-state checks}.

%
% ===== acknowledgements.tex =====
\section*{Acknowledgments}\addcontentsline{toc}{section}{Acknowledgments}
\begingroup\raggedright
This work was supported by the Shenzhen Science and Technology Program
(No.\ KQTD20240729102028011, JCYJ20250604140259001), the National
Natural Science Foundation of China (22573088), the Guangdong Basic
and Applied Basic Research Foundation (2026A1515010545), the Guangdong
Provincial Quantum Science Strategic Initiative
(Grant No.\ GDZX2503001), and the Guangdong Basic Research Center of
Excellence for Aggregate Science.\par\endgroup
% ===== end acknowledgements.tex =====
% ===== end body.tex =====
\FloatBarrier
\makeatletter\immediate\write\@auxout{\string\citation{BSTcontrol}}\makeatother
\bibliographystyle{achemso}
\begingroup
\small
\setlength{\bibsep}{3pt plus .5pt}
\hypersetup{urlcolor=ink}
\bibliography{references}
\endgroup
\clearpage
\endgroup
%
% ===== supporting.tex =====
\newgeometry{textwidth=16.8cm,top=1.95cm,bottom=1.82cm,footskip=9mm}
\setcounter{page}{1}
\renewcommand{\thepage}{S\arabic{page}}
\setcounter{section}{0}
\setcounter{figure}{0}
\setcounter{table}{0}
\setcounter{equation}{0}
\renewcommand{\thesection}{S\arabic{section}}
\renewcommand{\thefigure}{S\arabic{figure}}
\renewcommand{\thetable}{S\arabic{table}}
\renewcommand{\theequation}{S\arabic{equation}}
\renewcommand{\theHsection}{supp.\arabic{section}}
\renewcommand{\theHsubsection}{\theHsection.\arabic{subsection}}
\renewcommand{\theHfigure}{supp.\arabic{figure}}
\renewcommand{\theHtable}{supp.\arabic{table}}
\renewcommand{\theHequation}{supp.\arabic{equation}}
\captionsetup{hypcap=false}
\pdfbookmark[0]{Supporting Information}{support}
\phantomsection\label{si:start}
\begingroup\centering
{\large\bfseries\color{teal}Supporting Information\par}
\vspace{3pt}
{\Large\bfseries\color{ink}\papertitle\par}
\vspace{4pt}
\small\paperauthors\par
\paperaffiliation\par
\endgroup
\begingroup\linespread{.905}\small
\newcommand{\siline}[2]{\noindent\hyperref[#1]{\makebox[3em][l]{\ref*{#1}}#2}\dotfill\pageref{#1}\par}
\newcommand{\sigroup}[2]{\par\vspace{2pt}{\bfseries\siline{#1}{#2}}}
\medskip\noindent{\large\bfseries Contents}\par
%
% ===== si-contents.tex =====
\sigroup{si:sec:1}{ADAPT-VQE benchmarks and measurement costs}
\siline{si:sec:1.1}{Sensitivity to the full-pool gradient tolerance}
\siline{si:sec:1.2}{Accuracy and circuit size along bond stretches}
\siline{si:sec:1.3}{Energy accuracy at a common measurement budget}
\siline{si:sec:1.4}{Gaussian noise in BFGS parameter optimization}
\siline{si:sec:1.5}{Measurement cost with deterministic feedback in ADAPT-VQE}
\siline{si:sec:1.6}{Repeated ADAPT-VQE calculations at six geometries}
\sigroup{si:sec:2}{Molecular dynamics and enhanced sampling}
\siline{si:sec:2.1}{Comparing LLMs at a fixed starting conformation}
\siline{si:sec:2.2}{Starting structure and matched trajectories for alanine dipeptide}
\siline{si:sec:2.3}{Bias decisions and subsequent sampling}
\siline{si:sec:2.4}{Coverage and accuracy of the free-energy surface}
\siline{si:sec:2.5}{Alanine dipeptide at a common starting state}
\siline{si:sec:2.6}{Choosing Gaussian centers with widths and heights recorded from Astra}
\siline{si:sec:2.7}{Conformer coverage in alanine tetrapeptide and crystalline ibuprofen}
\sigroup{si:sec:3}{Minimum-energy conical intersection searches}
\siline{si:sec:3.1}{How AE-MECI conducts a search}
\siline{si:sec:3.2}{Singlet energy gaps at the optimized geometries}
% ===== end si-contents.tex =====
\endgroup
%
% ===== si-controls.tex =====
\newcommand{\ruleRows}{%
Astra & 14,565 & 1,825,652 & 571,212 & 2,411,429 & 26 & 20 & 19 & 108 \\
8 gradients initially & 20,481 & 10,793,276 & 1,544,980 & 12,358,737 & 26 & 0 & 0 & 108 \\
All gradients initially & 25,808 & 13,105,480 & 2,570,176 & 15,701,464 & 26 & 0 & 0 & 108 \\
8 initially, $\leq$5 iterations & 11,209 & 2,359,464 & 1,817,204 & 4,187,877 & 27 & 12 & 12 & 108 \\
All initially, $\leq$5 iterations & 13,993 & 1,941,148 & 2,654,900 & 4,610,041 & 27 & 10 & 10 & 108 \\
}
\newcommand{\repeatCosts}{%
CH$_4$ & 1.1 & 49,266 & 53,816 & 57,448 & 60,468 & 65,064 \\
CH$_4$ & 2.3 & 69,033 & 60,744 & 69,312 & 64,277 & 88,948 \\
PH$_3$ & 1.5 & 85,058 & 104,493 & 98,301 & 147,078 & 186,572 \\
PH$_3$ & 2.3 & 217,894 & 149,939 & 136,602 & 465,708 & 327,916 \\
HOCl & 1.9 & 53,855 & 57,757 & 66,829 & 86,568 & 92,599 \\
HOCl & 2.3 & 71,829 & 97,245 & 62,748 & 65,319 & 118,712 \\
\addlinespace[2pt]
H$_6$ & 1.2 & 9,904 & 9,474 & 9,895 & 15,195 & 7,706 \\
}
\newcommand{\repeatErrors}{%
CH$_4$ & 1.1 & 0.1979 & 0.1982 & 0.1982 & 0.1977 & 0.1978 \\
CH$_4$ & 2.3 & 1.6248 & 1.6182 & 1.6167 & 1.5686 & 1.5534 \\
PH$_3$ & 1.5 & 0.2730 & 0.2726 & 0.2717 & 0.2678 & 0.2683 \\
PH$_3$ & 2.3 & 1.0579 & 1.0642 & 1.1770 & 1.0144 & 1.2341 \\
HOCl & 1.9 & 0.5090 & 0.4890 & 0.5095 & 0.5196 & 0.4838 \\
HOCl & 2.3 & 0.6920 & 0.6748 & 0.7549 & 0.7879 & 0.7059 \\
\addlinespace[2pt]
H$_6$ & 1.2 & 1.5176 & 1.5301 & 1.5299 & 1.4254 & 1.5281 \\
}
\newcommand{\basinRows}{%
Astra & 0.522 & 0.857 & 0.893 & 0.558 & 1.000 & 0.445 & 0.712 \\
Adaptive-width WT & 1.646 & 1.295 & 1.579 & 1.652 & 1.192 & 1.140 & 1.417 \\
Fixed-width WT & 0.291 & 1.231 & 1.937 & 2.530 & 2.096 & 2.030 & 1.686 \\
Most populated bin & 2.175 & 1.378 & 1.959 & 2.644 & 2.058 & 2.884 & 2.183 \\
}
\newcommand{\surfaceRows}{%
Astra & 0.243 & 0.289 & 0.301 & 0.227 & 0.361 & 0.182 & 0.267 \\
Adaptive-width WT & 0.644 & 0.544 & 0.621 & 0.613 & 0.482 & 0.459 & 0.561 \\
Fixed-width WT & 0.229 & 0.467 & 0.816 & 0.988 & 0.817 & 0.807 & 0.687 \\
Most populated bin & 0.903 & 0.528 & 0.776 & 1.088 & 0.835 & 1.136 & 0.878 \\
}
\newcommand{\scheduleRows}{%
Fixed widths and heights & 2.175 & 1.378 & 1.959 & 2.644 & 2.058 & 2.884 & 0.878 \\
Widths from Astra & 2.725 & 2.064 & 1.947 & 0.603 & 1.060 & 1.972 & 0.704 \\
Heights from Astra & 1.327 & 2.300 & 1.024 & 1.086 & 1.443 & 2.059 & 0.648 \\
Both from Astra & 0.225 & 0.584 & 1.019 & 1.344 & 0.972 & 0.473 & 0.325 \\
\midrule
Astra chooses all settings & 0.522 & 0.857 & 0.893 & 0.558 & 1.000 & 0.445 & 0.267 \\
}
\newcommand{\visitRows}{%
Tetrapeptide & Astra & 1.297 & 1.224 & 1.579 &  &  &  &  \\
 & Adaptive-width WT & --- & 5.111 & --- &  &  &  &  \\
 & Fixed-width WT & 5.518 & 5.153 & --- &  &  &  &  \\
 & Recorded bias settings & 1.218 & 1.286 & 5.485 &  &  &  &  \\
\midrule
Crystal & Astra & 0.959 & 1.034 & 1.004 & 0.495 & 0.389 & 0.598 & 777.5 \\
 & Adaptive-width WT & --- & --- & --- & 4.868 & 2.396 & 5.420 & 296.0 \\
 & Fixed-width WT & --- & --- & --- & --- & --- & --- & 409.6 \\
\addlinespace[3pt]
Crystal, fixed & Astra selects centers & 0.803 & 1.101 & 1.151 & 0.340 & 0.517 & 0.189 & 629.3 \\
 & Density rule & 1.300 & 0.698 & 1.244 & 0.402 & 0.252 & 0.189 & 634.9 \\
 & Rule after 0.3 ns & 0.968 & 1.242 & 0.925 & 0.476 & 0.581 & 0.189 & 645.2 \\
}
\newcommand{\recordRows}{%
Opus 5.5 & 236 & 19 & 217 & 9 \\
Codex & 198 & 28 & 170 & 18 \\
\midrule
Total & 434 & 47 & 387 & 27 \\
}
\newcommand{\gapRows}{%
C12 & Starting & 699.4 & 604.4 & 880.7 & 977.0 \\
C12 & Optimized & 1,012.4 & 961.8 & 884.6 & 941.6 \\
C16 & Starting & 1,566.5 & 1,307.5 & 256.4 & 375.0 \\
C16 & Optimized & 1,634.0 & 1,392.3 & 199.0 & 219.2 \\
}
\newcommand{\controlplot}[2]{\par\medskip\noindent\begin{minipage}{\linewidth}\centering
\includegraphics[width=\linewidth]{figures/#1.pdf}\par
\captionsetup{skip=3pt}\captionof{figure}{#2}\end{minipage}\par\medskip}
\newenvironment{controltable}[1]{\par\medskip\noindent\begin{minipage}{\linewidth}\centering
\captionsetup{skip=5pt}\captionof{table}{#1}\small\setlength{\tabcolsep}{4pt}}{\end{minipage}\par\medskip}
% ===== end si-controls.tex =====
%
% ===== si-vqe.tex =====
\section{ADAPT-VQE benchmarks and measurement costs}\label{si:sec:1}\label{app:support}
We express measurement costs in equivalent energy evaluations (EE). $N$ counts variational parameters, and $G$ is the full-pool gradient norm. Energy errors are absolute differences from the full configuration interaction energy in the same basis.
\begin{center}\begin{minipage}{.98\linewidth}
\captionof{table}{\label{si:tab:1}H$_6$ at 1.2~\AA. ADAPT-VQE compared with AE-ADAPT-VQE. We varied the screening size with Astra and compared three models at $m=8$. The last four columns give direct energy, pool derivative, parameter derivative, and total costs.}
\centering\smallskip\begin{tabular}{@{}lrrrrrrrr@{}}\toprule
Method & $m$ & $N$ & Error (mHa) & $G$ (Ha) & Energy & Pool & Parameter & Total \\ \midrule
ADAPT-VQE & -- & 32 & 1.5537 & 0.009669 & 193 & 15444 & 21612 & 37249 \\
GPT-6-Astra & 8 & 34 & 1.5176 & 0.002589 & 132 & 2316 & 7456 & 9904 \\
GPT-6-Astra & 2 & 33 & 1.5424 & 0.007686 & 145 & 1656 & 8960 & 10761 \\
GPT-6-Astra & 4 & 34 & 1.5360 & 0.007167 & 159 & 1524 & 8252 & 9935 \\
GPT-6-Astra & 16 & 34 & 1.5111 & 0.001645 & 136 & 3028 & 8748 & 11912 \\
GPT-6-Astra & 32 & 33 & 1.5429 & 0.008044 & 130 & 4456 & 11312 & 15898 \\
GPT-6-Sol & 8 & 34 & 1.4929 & 0.004376 & 125 & 1940 & 8788 & 10853 \\
GPT-6-Luna & 8 & 63 & 0.7381 & 0.009113 & 237 & 12360 & 19480 & 32077 \\
\bottomrule\end{tabular}\end{minipage}\end{center}

\noindent\textbf{Allocating measurements during circuit construction.} The task prompt asked Astra to reach $G<0.01$~Ha while keeping both the final parameter count and the cumulative measurement cost low. One sentence linked the two objectives to the observations available during the run. \emph{\lq\lq Use your measured gradients and recent optimization progress to weigh these objectives.\rq\rq} The LLM also received the costs of previous operations. It could choose how many excitations to add and which angles to optimize. The FCI energy was withheld.

The $m=8$ trajectory in Figure~\siplotref{si:fig:1} comprised 17 measurements of selected gradients, 18 circuit growth steps, 19 angle optimizations, and 3 full-pool checks. Each check measured all 63 candidates at a cost of 468~EE. At decision 37, $G$ was 0.477~Ha. The circuit had not changed, so the gradients from the check could be used immediately. Astra requested the two highest-ranked eligible excitations. The growth step cost one energy evaluation. Relative to FCI, the error fell from 23.30 to 16.00~mHa at the initial angles. Optimizing the two new angles brought it to 12.32~mHa.

At decision 55, $G$ was 0.0156~Ha. Astra kept the 34-parameter circuit and relaxed every angle. The two optimizations took nearly the same number of joint energy and gradient evaluations, seven at decision 39 and eight at decision 56. Their respective derivative counts were 14 and 272, and their costs were 119 and 1,896~EE. The second optimization reduced the energy by only 0.049~mHa, yet the final check at decision 57 gave $G=0.00259$~Ha. This trajectory illustrates how the scope of an optimization affects its cost and how little the energy can change as the gradient falls below tolerance.

\clearpage
\noindent\begin{minipage}{\linewidth}\centering\includegraphics[width=.88\linewidth]{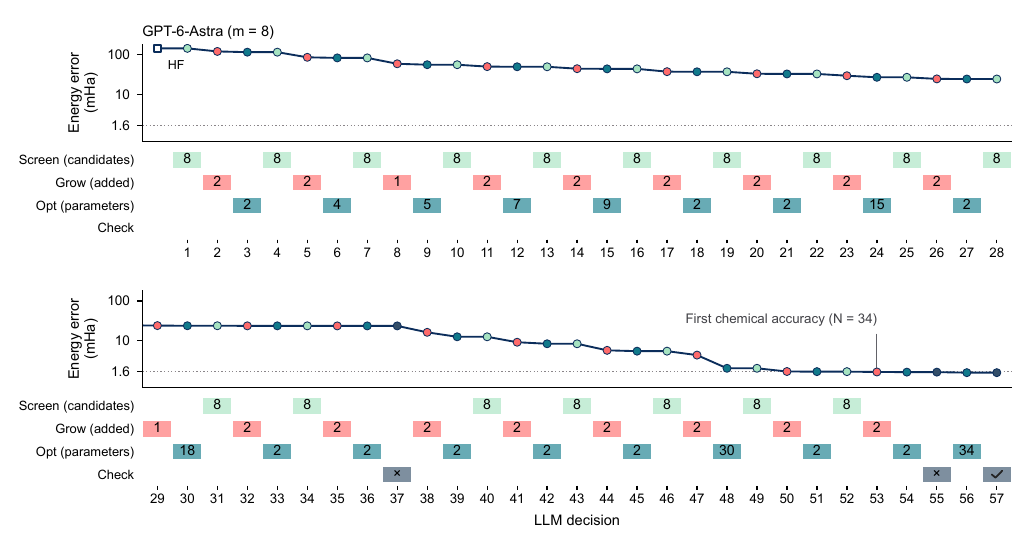}\captionof{figure}{\label{si:fig:1}Energy error and all 57 decisions for GPT-6-Astra at $m=8$ in H$_6$ at 1.2~\AA. Read the upper strip first. Cells count candidates screened, operators added or angles optimized (Opt). Crosses indicate $G\geq0.01$~Ha and the tick marks $G<0.01$~Ha. The error first fell below 1.6~mHa (dotted line) with 34 parameters.}\end{minipage}

We recorded the final energy and circuit size for all 135 bond-scan calculations and counted each type of operation in the 27 AE-ADAPT-VQE runs. For the eight H$_6$ calculations in Table~\ref{si:tab:1}, we tracked the energy error and circuit size after each operation. The energy reference at each geometry is full configuration interaction in the same basis.

\subsection{Sensitivity to the full-pool gradient tolerance}\label{si:sec:1.1}
\begin{figure}[htbp]\centering\includegraphics[width=.98\linewidth]{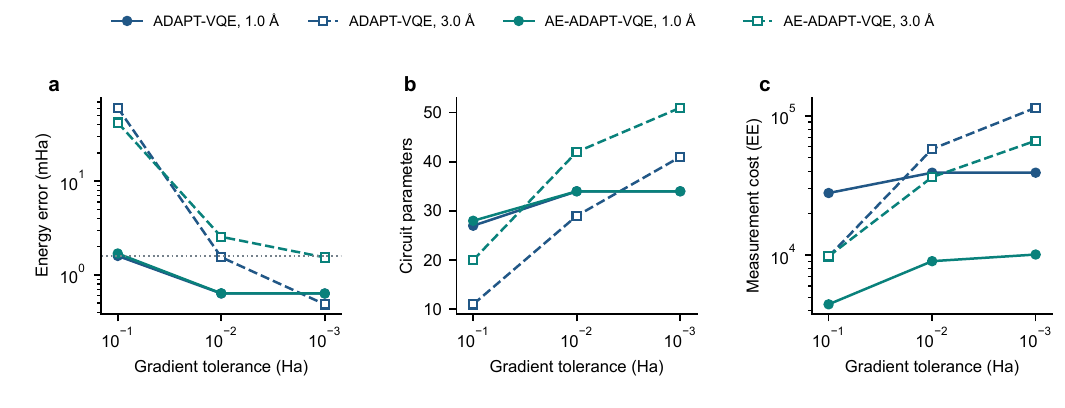}
\caption{\label{si:fig:2}Sensitivity to the stopping tolerance in linear H$_6$. Each run stopped when a full-pool check first gave $G$ below the specified tolerance. The H--H spacings were 1.0 and 3.0~\AA. (a) Absolute error relative to FCI. The dotted line marks 1.6 mHa. (b) Number of circuit parameters. (c) Total cost including the final gradient check (EE).}
\label{fig:h6threshold}\end{figure}

Each method started from the Hartree--Fock determinant in a separate calculation at each of two H--H spacings and three gradient tolerances. AE-ADAPT-VQE used the same objectives as in the noiseless bond scans. GPT-6-Astra chose among eight-candidate screening, growth, parameter optimization and an explicit full-pool check. ADAPT-VQE measured all candidate gradients at each iteration, added one operator per growth step and optimized all circuit parameters. Costs include the check at which the full-pool gradient norm fell below tolerance. The 12 calculations in Figure~\siplotref{fig:h6threshold} are independent of the 135 bond-scan calculations.

At 3.0~\AA, the final energy error for AE-ADAPT-VQE was 42.139 mHa at a tolerance of 0.1 hartree and 1.536 mHa at 0.001 hartree. At the tighter tolerance ADAPT-VQE reached 0.485 mHa. The respective costs at that tolerance were 66,174 and 114,095 equivalent energy evaluations. Both errors fell below 1.6 mHa. AE-ADAPT-VQE used fewer evaluations in five of the six matched conditions. At the loosest tolerance and the stretched geometry (3.0~\AA), it used 9,814 evaluations compared with 9,780 for ADAPT-VQE.

\FloatBarrier

\clearpage
\subsection{Accuracy and circuit size along bond stretches}\label{si:sec:1.2}
\begin{figure}[htbp]\centering\includegraphics[width=.99\linewidth]{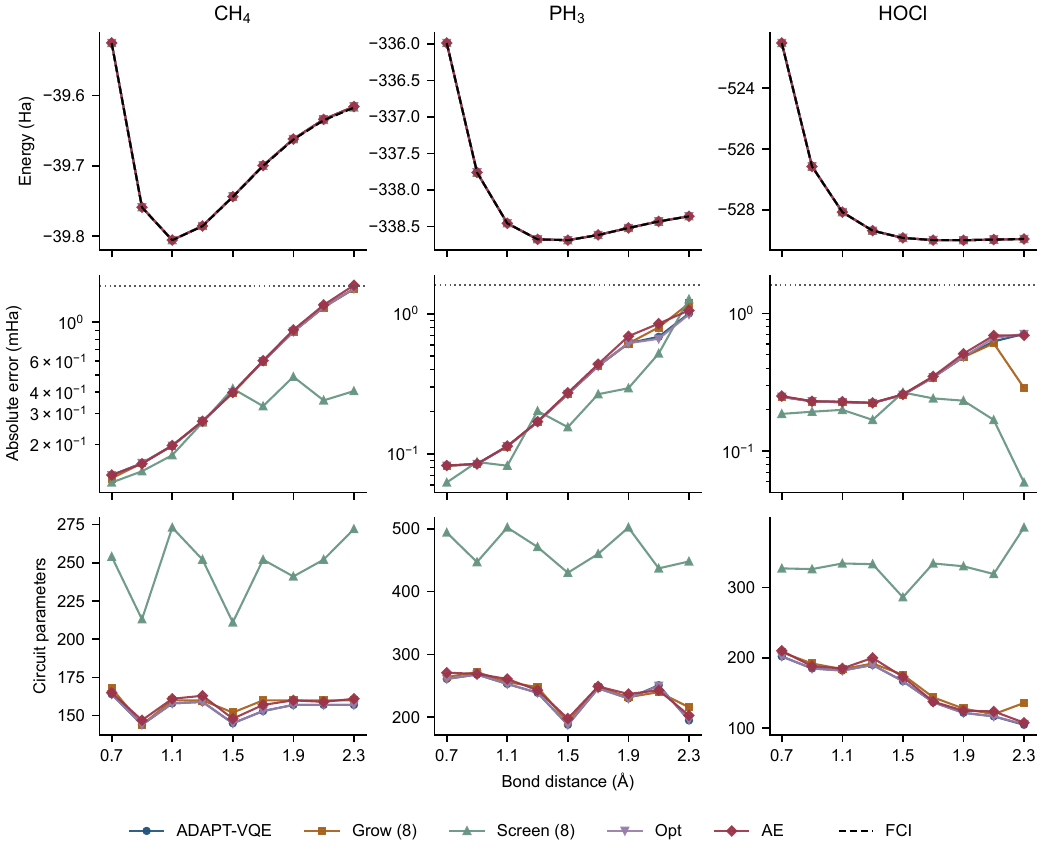}
\caption{\label{si:fig:3}Energy, absolute error, and circuit size when $G$ first fell below 0.01~Ha. Screen (8) measures eight gradients per step. Grow (8) adds eight operators at a time. Opt relaxes only the newest angle except at every fifth addition, when it relaxes all angles. Each column covers nine geometries. The dashed curve in the top row gives the FCI reference and the dotted line in the middle row marks 1.6 mHa. Nearly coincident total energies are resolved in the error panels.}\label{fig:scanaccuracy}\end{figure}

The energy scale of bond dissociation can obscure millihartree differences between approximate wave functions. Figure~\siplotref{fig:scanaccuracy} shows each energy curve together with its absolute deviation from the same-basis full configuration interaction (FCI) energy and the number of variational parameters required to pass the pool-gradient check. One C--H bond varies in CH$_4$, while all three P--H bonds stretch together in PH$_3$. In HOCl the O--Cl distance varies.
\FloatBarrier
\clearpage\subsection{Energy accuracy at a common measurement budget}\label{si:sec:1.3}
At each budget we used the energy and cumulative cost after the last operation completed within that budget. If the run had already stopped, we used its final values. We used FCI only to assess accuracy afterward. The policies received the same objectives as in the main comparison and had no advance knowledge of the analysis budgets. For each budget, we recorded the actual cost, circuit size, energy error, and convergence status.

At 100,000~EE, the 27 AE-ADAPT-VQE calculations comprised 19 geometries with $G<0.01$~Ha and errors of at most 1.6~mHa, seven within 1.6~mHa of FCI without a successful gradient check, and one with a successful check but an error above 1.6~mHa. All seven in the second group came from the PH$_3$ scan. The last case was CH$_4$ at 2.3~\AA. By 300,000~EE, AE-ADAPT-VQE had completed all 27 calculations. For Grow (8) at this budget, all 27 energies were within 1.6~mHa, although only seven calculations had passed the gradient check. The budget curves therefore distinguish the accuracy of the available energy from the information available to the algorithm for stopping.
\begin{figure}[htbp]\centering\includegraphics[width=.99\linewidth]{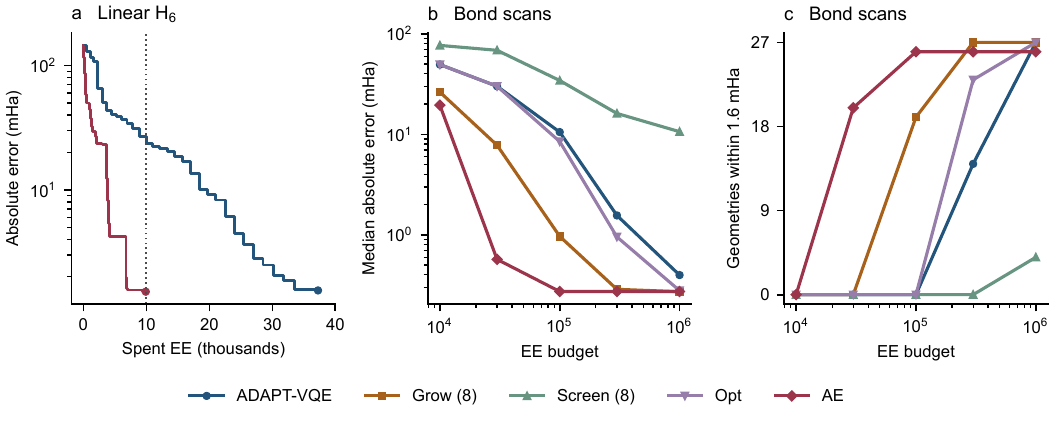}
\caption{\label{si:fig:4}Accuracy available within a measurement allowance. (a) Each step shows the energy error after a completed operation in H$_6$ at 1.2~\AA\ for ADAPT-VQE and GPT-6-Astra with $m=8$. The dotted line marks 10,000 EE. (b,c) Median error and number of geometries within 1.6 mHa for each policy across the same 27 geometries at allowances from 10,000 to 1,000,000 EE. Every geometry contributes to each budget, including those still above the gradient tolerance.}\label{fig:equalEE}\end{figure}\FloatBarrier

\clearpage\subsection{Gaussian noise in BFGS parameter optimization}\label{si:sec:1.4}
For linear H$_6$ at an H--H spacing of 1.2~\AA, all three policies started from the Hartree--Fock determinant and used BFGS to optimize the circuit parameters. Each energy and each active derivative returned to BFGS, including during line searches, received an independent zero-mean Gaussian perturbation with standard deviation $10^{-3}$~Ha for energies and $10^{-3}$~Ha/rad for derivatives. Initial energies, direct energies evaluated after growth, and operator-pool gradients were exact. Each trajectory ended at its first successful full-pool check ($G<0.01$~Ha). We evaluated the unperturbed energy of each saved circuit against the same-basis FCI reference.

Grow (8) made 299 joint energy and gradient evaluations, compared with 717 for Astra. The cost of each call depended on the derivatives requested. Across its trajectory, Astra evaluated 6,016 parameter-gradient components, compared with 12,816 for Grow (8). Under four-shift accounting, these derivatives cost 40,872 and 89,596~EE, respectively. The two final energies differed by 0.00466~mHa (Table~\ref{si:tab:2}). The difference of 48,724~EE in parameter derivatives, plus 1,276~EE in pool derivatives and an offset of 445~EE in direct energies, gives a net saving of 49,555~EE for Astra. These are differences between the recorded trajectories under the specified perturbation.
\begin{center}\begin{minipage}{.98\linewidth}\centering
\captionof{table}{\label{si:tab:2}Final results with BFGS for H$_6$ at 1.2~\AA\ under Gaussian optimizer noise. Each row reports one trajectory. Error is the unperturbed energy above FCI, and $G$ is the full-pool gradient norm when the run stopped. Total EE includes the stopping check.}
\smallskip\small\begin{tabular}{@{}lrrrrr@{}}\toprule
Policy & Parameters & Joint evaluations & Total EE & Error (mHa) & $G$ (Ha) \\ \midrule
ADAPT-VQE & 40 & 1,065 & 175,814 & 1.546 & 0.00957 \\
Grow (8) & 80 & 299 & 95,044 & 1.531 & 0.00700 \\
Astra ($m=8$) & 41 & 717 & 45,489 & 1.535 & 0.00624 \\
\bottomrule\end{tabular}\end{minipage}\end{center}
\begin{figure}[htbp]\centering\includegraphics[width=.97\linewidth]{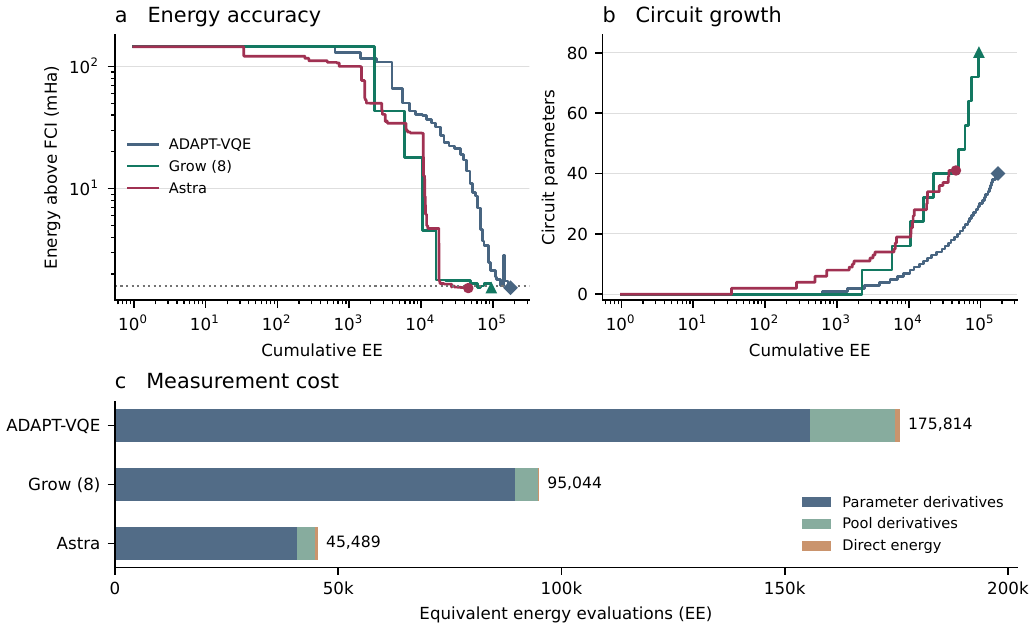}
\caption{\label{si:fig:5}H$_6$ at 1.2~\AA\ with Gaussian noise in BFGS parameter optimization. (a) Energy above FCI and (b) circuit size at each saved state against cumulative EE. The dotted line marks 1.6~mHa. Final symbols mark the check that gave $G<0.01$~Ha. (c) Measurement costs for parameter derivatives, operator-pool derivatives and direct energy evaluations. Totals include all three contributions.}\label{fig:optgaussian}\end{figure}\FloatBarrier

\clearpage
\subsection{Measurement cost with deterministic feedback in ADAPT-VQE}\label{si:sec:1.5}
Two deterministic rules used their own measured gradients to schedule screening, growth, optimization and full-pool checks. Both reached $G<0.01$~Ha at all 27 geometries. Shortening the parameter optimizations substantially reduced the measurement cost of both rules (Figure~\siplotref{fig:feedback}).

\controlplot{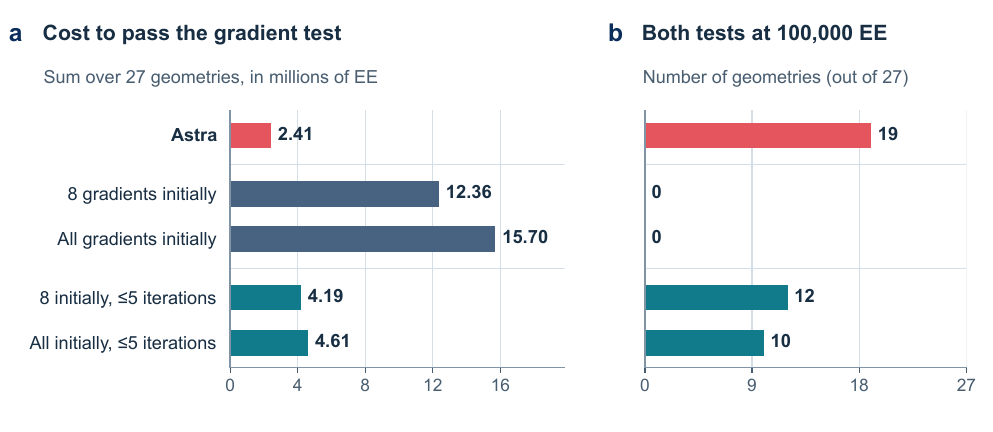}{\label{si:fig:6}Measurement cost and accuracy on three nine-point scans. (a) Total cost through the first successful full-pool check, including the check itself. (b) Number of geometries with both $G<0.01$~Ha and an absolute energy error of at most 1.6~mHa at the last complete operation within 100,000~EE per geometry. The Astra row uses the original runs from Figure~\ref{fig:h6}. Labels specify how many gradients each rule measured before adding any operators. Two variants limited every BFGS optimization to five iterations.\label{fig:feedback}}

\noindent\textbf{Feedback rules.} The first rule initially screened eight candidates, prioritizing double excitations with small orbital energy gaps. The second measured the entire pool before the first addition. They added up to four and two excitations per step, respectively, and initialized each angle using the measured gradient and the orbital energy gap. Subsequent screens used earlier gradients to rank candidates for measurement. Growth required a fresh gradient at the current circuit. The rules optimized all angles in circuits of up to six parameters and returned to global optimization after 24 or 16 new parameters, respectively, or when progress slowed.

The initial settings allowed five BFGS iterations on new angles or ten on all angles, with a gradient tolerance of $10^{-5}$. An additional global relaxation allowed 15 iterations at $10^{-6}$. After examining part of the scans and the settings commonly chosen by Astra, we ran both rules again with a five-iteration limit and a tolerance of $10^{-3}$ for every optimization. This exploratory comparison changed both settings together. The full-pool stopping threshold stayed fixed.

\begin{controltable}{\label{si:tab:3}Costs up to and including the check that gave $G<0.01$~Ha (EE) and counts at 100,000~EE per geometry. Columns $E$ and $G$ count geometries meeting each test, including those that met both. The last column counts pairs of geometries whose energy difference agrees with FCI within 1.6~mHa. The 36 pairs per scan share nine geometries.\label{tab:feedback}}
\begin{tabular*}{.99\linewidth}{@{\extracolsep{\fill}}lrrrrrrrr@{}}\toprule
& \multicolumn{4}{c}{Cost to reach $G<0.01$~Ha} & \multicolumn{4}{c}{At 100,000 EE per geometry}\\
\cmidrule(lr){2-5}\cmidrule(l){6-9}
Policy & Energy & Parameter & Pool & Total & $E$ & $G$ & Both & Pairs\\\midrule
\ruleRows\bottomrule\end{tabular*}
\end{controltable}

Astra used 80.5\% and 84.6\% fewer EE than the two initial rules, respectively, when summed over all 27 geometries. Parameter derivatives accounted for 90.2\% and 84.9\% of these savings. With shorter optimizations the savings fell to 42.4\% and 47.7\%, and pool derivatives accounted for 70.1\% and 94.8\% of the remaining difference. For the rule starting with eight gradients and limiting BFGS to five iterations, the reduction ranged from 6.0\% for CH$_4$ to 38.4\% for HOCl and 52.1\% for PH$_3$. Astra used fewer EE than this rule at 22 of 27 geometries and fewer than the corresponding rule starting with all gradients at all 27. Astra and both rules with the five-iteration limit reproduced the 108 energy differences within 1.6~mHa at 100,000~EE per geometry (Table~\ref{tab:feedback}). EE excludes model inference.

\clearpage
\subsection{Repeated ADAPT-VQE calculations at six geometries}\label{si:sec:1.6}
At six preselected geometries, we repeated the Astra calculation twice from the Hartree--Fock determinant. Each repeat cost 40.4--44.8\% less in total than the rules limited to five BFGS iterations (Figure~\siplotref{fig:repeated}). At 100,000~EE per geometry, both criteria were met at three and four geometries in the repeats and at four and three with the rules.

\controlplot{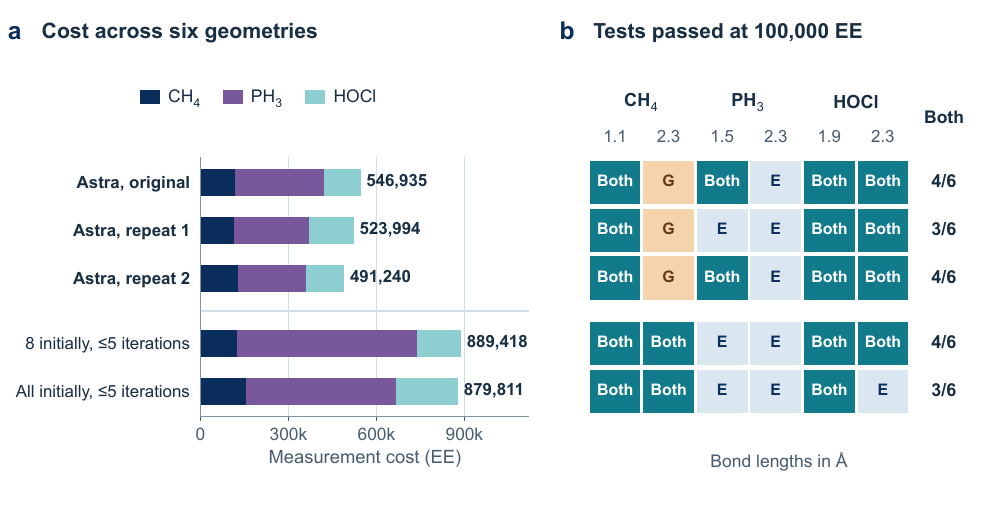}{\label{si:fig:7}Cost and outcome for six geometries from the scans. (a) Costs include the final check. Each color represents two geometries. (b) Within 100,000~EE, $E$ denotes an error of at most 1.6~mHa and $G$ a full-pool gradient norm below 0.01~Ha. The right column counts geometries meeting both criteria.\label{fig:repeated}}

\begin{controltable}{\label{si:tab:4}Cost and absolute energy error at the first full-pool check below 0.01~Ha. Distances are in \AA. The separate H$_6$ calculation at 1.2~\AA\ is excluded from the six-point totals. The rules initially measured eight or all candidate gradients. Each ran once per geometry.\label{tab:repeated}}
\begin{tabular*}{.97\linewidth}{@{\extracolsep{\fill}}lrrrrrr@{}}\toprule
& & \multicolumn{3}{c}{Astra} & \multicolumn{2}{c}{Deterministic feedback}\\
\cmidrule(lr){3-5}\cmidrule(l){6-7}
Molecule & Distance & Original & Repeat 1 & Repeat 2 & 8 initially & All initially\\\midrule
\multicolumn{7}{@{}l}{\textit{Measurement cost (EE)}}\\[2pt]\repeatCosts
\midrule\multicolumn{7}{@{}l}{\textit{Absolute energy error (mHa)}}\\[2pt]\repeatErrors
\bottomrule\end{tabular*}
\end{controltable}

At 2.3~\AA\ in PH$_3$, all five runs met only the energy criterion within 100,000~EE. This geometry accounted for 315,769 and 329,106~EE saved by the two repeats relative to the rule starting with eight gradients. Excluding both PH$_3$ points after the comparison reduced the savings to 2.6\% and 7.3\% against this rule and 26.2\% and 29.8\% against the other.

For stretched CH$_4$, all three Astra runs passed the gradient check with errors just above 1.6~mHa. For H$_6$, starting with all gradients cost less than any Astra run. An indexing error also produced an extra HOCl trajectory at 1.7~\AA\ (82,973~EE, 0.348~mHa). We retained it separately and completed both planned repeats at 1.9~\AA.
% ===== end si-vqe.tex =====
\clearpage%
% ===== si-md.tex =====
\section{Molecular dynamics and enhanced sampling}\label{si:sec:2}

\noindent\textbf{Dipeptide controls.} The fixed-width well-tempered (WT) protocol used $12^\circ$ per torsion, an initial Gaussian height of 0.20~kcal/mol, a bias factor of 6, and a 1~ps interval during bias construction. Astra retained this interval and bias factor and chose widths between $6^\circ$ and $40^\circ$. The density rule (Most populated bin) grouped sampled configurations into $30^\circ\times30^\circ$ torsion bins and selected the point nearest the center of the most populated bin. Each cycle began with a Gaussian of height 1.0~kcal/mol at that point and continued with the fixed-width protocol. Adaptive-width WT used a 1,000-step diffusion window, widths bounded by 0.105 and 0.698~rad, an initial height of 0.29~kcal/mol, and a bias factor of 10.

We selected the fixed- and adaptive-width WT settings before production. For each method we tested three settings over 320,000 steps each. We scored each setting by the smaller of the two within-core effective sample sizes multiplied by $1+\ln(1+n)$, where $n$ counts switches in the sequence of core assignments. The pilot calculations used no independent free-energy reference. The three fixed-width trials each visited only one core in the scoring window and tied at zero, so we used the first setting. The adaptive-width trials gave scores of 0, 37.6, and 20.2. These calibration runs lie outside the 6~ns production budgets.

\noindent\textbf{Basin reference.} We used eight independent replica-exchange ladders with nine temperatures (300, 340, 385, 436, 494, 560, 635, 720, and 817~K). The restraint was $k[1-\cos(\phi-70^\circ)]$, with $k=1.5$~kcal/mol for four ladders and $k=3.0$~kcal/mol for the other four. Neighboring replicas attempted exchanges on alternating pairs every 1~ps. For each replica we discarded 2~ns and retained 8~ns. The eight ladders accounted for 360,000,000 integration steps. Earlier umbrella calculations added 381,600,000 steps to the total cost but contributed no frames to the final estimate.

Multistate Bennett reweighting to the unrestrained ensemble at 300~K gave 1.9964~kcal/mol. Refining the integration grid gave 1.9966~kcal/mol. The 95\% Student-$t$ half-width for the mean of the eight ladder estimates was 0.098~kcal/mol. This interval describes uncertainty in the reference alone.

\begin{longtable}{@{}ll@{}}

\caption{Independent checks\label{si:tab:5} on the dipeptide free-energy reference (kcal/mol).}\\\toprule

Diagnostic & Estimates \\\midrule\endfirsthead\toprule Diagnostic & Estimates \\\midrule\endhead

Eight ladders (1--4) & 2.1658, 1.9022, 2.0142, 2.0066 \\

Eight ladders (5--8) & 1.9478, 1.8967, 1.8387, 2.1440 \\

Replicate estimates & 2.0498, 1.9417 \\

Trajectory halves & 1.9738, 2.0189 \\

Restraint strengths & 1.9947, 1.9953 \\

\bottomrule\end{longtable}

\subsection{Comparing LLMs at a fixed starting conformation}\label{si:sec:2.1}
GPT-6-Astra, GPT-6-Sol, and GPT-6-Luna received the same initial coordinates and velocities (Figure~\siplotref{fig:mdpairs}a,b), task instructions, and available bias controls. Each model made 20 decisions during its own 6~ns trajectory.

\begin{figure}[htbp]\centering\includegraphics[width=.67\linewidth]{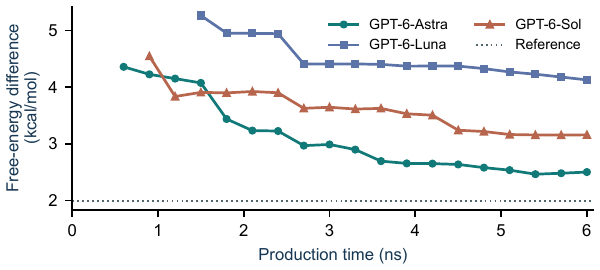}\caption{\label{si:fig:8}Reweighted free-energy difference between C7ax and C7eq in alanine dipeptide for three LLMs, from the common starting state in Figure~\ref{fig:md}. Points are shown once both cores have contributed samples. The 6 ns absolute errors are 0.505, 1.163 and 2.134 kcal/mol for Astra, Sol and Luna, respectively.}\end{figure}\FloatBarrier

\clearpage\subsection{Starting structure and matched trajectories for alanine dipeptide}\label{si:sec:2.2}
\begin{figure}[htbp]\centering\includegraphics[width=.96\linewidth]{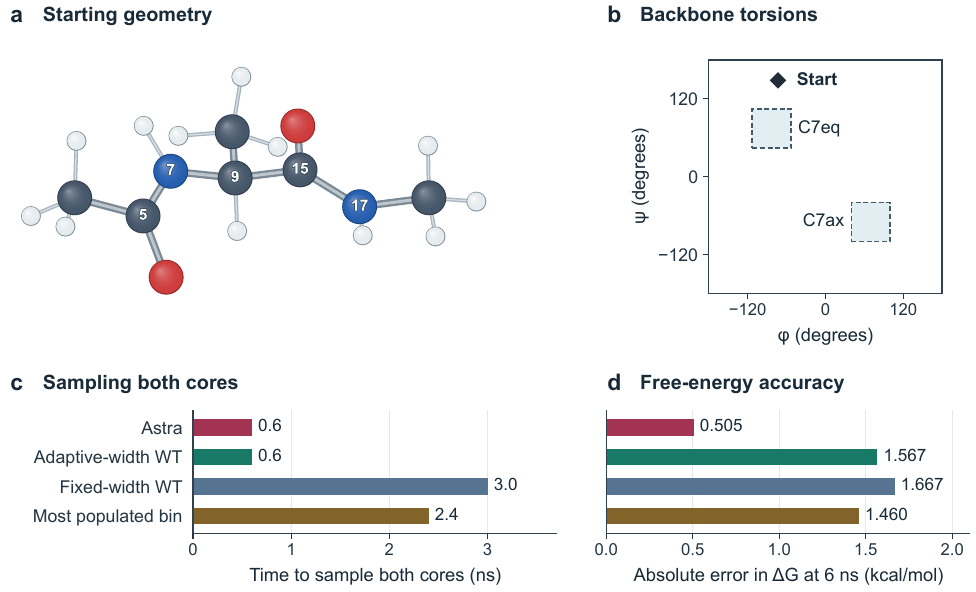}
\caption{\label{si:fig:9}Common starting state and outcomes for four bias policies. (a) Projection of the initial coordinates. Atom indices define $\phi$ (5, 7, 9, 15) and $\psi$ (7, 9, 15, 17). Carbon, nitrogen, oxygen, and hydrogen are gray, blue, red, and white. (b) Initial torsions (diamond) and the two $60^\circ\times60^\circ$ cores. (c) Time until both cores had contributed samples, assessed every 0.3~ns. (d) Absolute error in the reweighted basin free-energy difference at 6~ns relative to 1.996~kcal/mol. Each row in (c,d) refers to one trajectory.}\label{fig:mdpairs}\end{figure}

We minimized the energy of alanine dipeptide (Ace--Ala--NMe) in vacuum with Amber99SB, assigned velocities at 300~K, and propagated the system for 20~ps without bias or torsional restraints. The final frame supplied the positions and velocities of all 22 atoms for every dipeptide trajectory shown in Figures~\ref{fig:md} and \siplotref{si:fig:8}--\siplotref{si:fig:11}. Each 6~ns production run began with zero accumulated bias.

In this frame, $(\phi,\psi)=(-73.067^\circ,148.355^\circ)$ (Figure~\siplotref{fig:mdpairs}a,b). The C7eq core spans $44^\circ$ to $104^\circ$ in $\psi$, so the initial configuration lies outside that core despite its proximity in $\phi$. It also lies outside C7ax. Only frames collected during the fixed-bias sampling windows entered the population estimates. The first estimate required at least one frame from each core. Astra and adaptive-width WT both met this condition at 0.6~ns, although their errors differed by 1.062~kcal/mol at 6~ns.

\FloatBarrier

\noindent\textbf{Peptide and crystal sampling.} Both peptides used a Langevin friction coefficient of 2~ps$^{-1}$. For the tetrapeptide, fixed-width WT used widths of 0.35~rad, an initial height of 1.2~kJ/mol, a bias factor of 20, and a 1~ps interval. Adaptive widths used a 500-step window and a lower bound of 0.1~rad. Each backbone angle switched its binary assignment on entry into $(-2.2,-1.8)$ or $(0.8,1.2)$~rad. For the crystal, fixed-width WT used 0.10~rad, 0.24~kJ/mol, a bias factor of 5, and a 2~ps interval. The adaptive protocol used a 1,000-step window and bounds of 0.10--0.698~rad. The LLM could select widths of $5^\circ$--$40^\circ$ in the crystal and $6^\circ$--$40^\circ$ in the tetrapeptide. The crystal simulations used particle-mesh Ewald electrostatics, velocity-rescaling temperature coupling, and anisotropic Berendsen pressure coupling. The molecular state and cumulative bias were retained between cycles.

\noindent\begin{minipage}[t]{.48\linewidth}\centering\small\captionof{table}{\label{si:tab:6}Tetrapeptide basin first visits (ns).}\begin{tabular}{@{}lrrr@{}}\toprule State & Fixed WT & Adaptive WT & AE-MetaD \\\midrule
1 & 0.000 & 0.000 & 0.000 \\

2 & 0.033 & 0.470 & 0.025 \\

3 & 0.447 & 1.193 & 0.385 \\

4 & 0.429 & 1.568 & 0.675 \\

5 & 1.966 & 3.461 & 0.916 \\

6 & 2.307 & 3.933 & 0.776 \\

7 & 2.800 & 4.491 & 1.266 \\

8 & 3.030 & 4.381 & 1.282 \\
\bottomrule\end{tabular}\end{minipage}\hfill\begin{minipage}[t]{.48\linewidth}\centering\small\captionof{table}{\label{si:tab:7}Crystal core first visits (ns). Dashes mark cores unvisited at 6 ns.}\begin{tabular}{@{}lrrr@{}}\toprule State & Fixed WT & Adaptive WT & AE-MetaD \\\midrule
c1 & 0.000 & 0.000 & 0.000 \\

c2 & 2.467 & 0.981 & 0.094 \\

c3 & 2.566 & 1.060 & 0.108 \\

c4 & --- & --- & 0.643 \\

c5 & --- & 5.124 & 0.386 \\

c6 & --- & --- & 1.515 \\
\bottomrule\end{tabular}\end{minipage}

\clearpage\subsection{Bias decisions and subsequent sampling}\label{si:sec:2.3}
In each system the LLM could place a Gaussian at a sampled configuration and set the widths and initial height of regular well-tempered deposits. Setting both heights to zero left the accumulated potential unchanged. The italicized phrases below are excerpts from the task prompts. The examples pair the information available at a decision with the action recorded at that time and the observations that followed.

\begin{figure}[htbp]\centering\includegraphics[width=.89\linewidth]{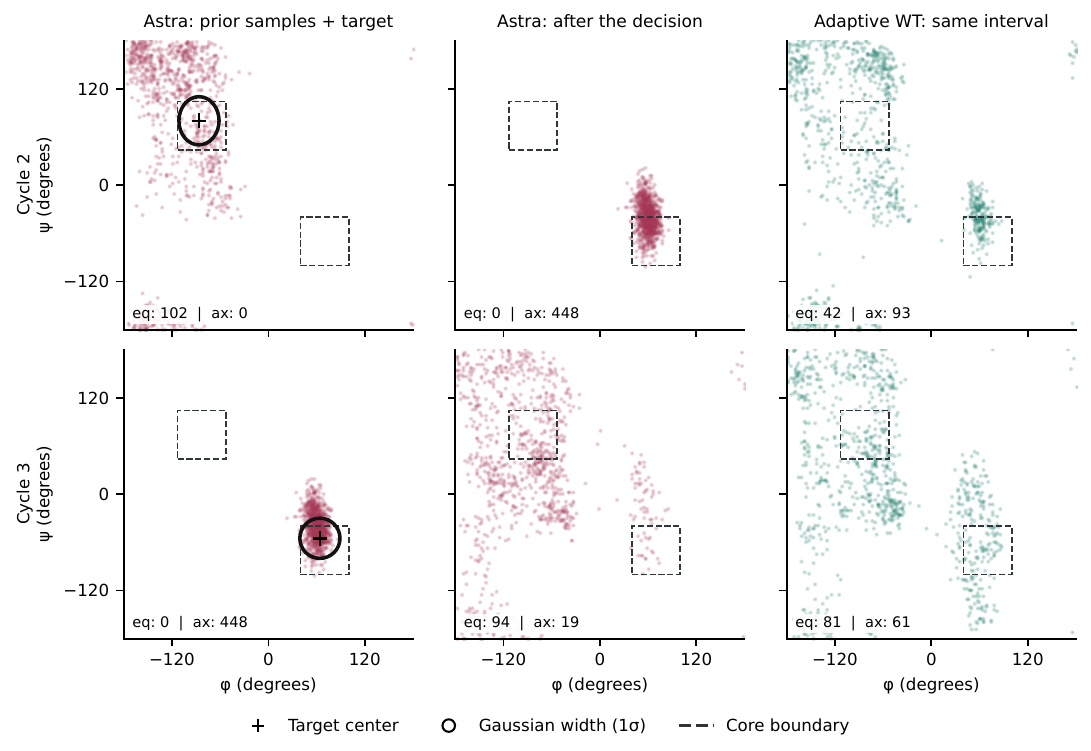}
\caption{\label{si:fig:10}Successive bias decisions and observed configurations in the Figure~\ref{fig:md} trajectory. Rows are cycles 2 and 3 (0.3--0.6 and 0.6--0.9~ns). Left, samples collected at fixed bias before each decision. The cross marks the center Astra chose for the next Gaussian. The ellipse shows one Gaussian standard deviation along each torsion. The targeted height was 1.5~kcal/mol in both cycles. Middle, Astra's following collection window. Right, the corresponding window for adaptive-width WT. Dashed boxes mark the C7eq (upper left) and C7ax (lower right) cores. Counts are unweighted frame totals.}\label{fig:actionwindows}\end{figure}

\noindent\textbf{Alanine dipeptide.} The prompt asked Astra to \emph{\lq\lq estimate the physical basin free energy B minus A accurately with few force evaluations.\rq\rq} A and B denoted C7eq and C7ax. The first 900 collected frames included 102 in C7eq and none in C7ax. Astra placed a 1.5~kcal/mol Gaussian at $(-86.3^\circ,80.1^\circ)$ in C7eq. The following window contained 448 frames in C7ax and none in C7eq. Astra then targeted $(64.2^\circ,-55.0^\circ)$ in C7ax and reduced the initial height of regular deposits from 0.5 to 0.3~kcal/mol. Both cores contributed to the next window (Figure~\siplotref{fig:actionwindows}).

\FloatBarrier

Astra held the bias fixed from 3.9 to 5.7~ns. The six collection windows contributed another 150 frames in C7eq and 118 in C7ax. The cumulative estimate fell from 2.654 to 2.481~kcal/mol during this interval and ended at 2.502~kcal/mol after deposition resumed. The reference free energy was unavailable to the LLM.

\noindent\textbf{Alanine tetrapeptide.} The instruction was \emph{\lq\lq Maximize the number of distinct metastable basins visited at a fixed MD budget.\rq\rq} After 1.2~ns, the counts for basins 7 and 8 were still zero. Astra selected a sampled backbone configuration and widths of $35^\circ$, $40^\circ$, and $35^\circ$ for the three torsions. The trajectory reached both during the next 100~ps of bias construction, at 1.266 and 1.282~ns. At 1.5~ns Astra learned that all eight basins had been visited and held the bias fixed for the next cycle. It made no new deposits in 14 of the final 15 cycles.

\noindent\textbf{Crystalline ibuprofen.} The prompt prioritized a first visit to a core other than c1, then entry into any of c4--c6. It continued, \emph{\lq\lq Once both are reached, continue exploring distinct conformer cores.\rq\rq} At 0.3~ns only c1--c3 had been visited. Astra selected a center in c1 near $(170^\circ,-177^\circ)$ and increased the width along the local torsion from $30^\circ$ to $40^\circ$. The trajectory entered c5 at 0.386~ns. The next target was near c5 at $(21.6^\circ,-85.5^\circ)$. The trajectory reached c4 at 0.643~ns and c6 at 1.515~ns. Both height settings remained at their upper bounds throughout. These observations describe the complete bias protocol. Section~\ref{sec:coverage} compares center choices at fixed widths and nominal heights.

\clearpage\subsection{Coverage and accuracy of the free-energy surface}\label{si:sec:2.4}
To test whether agreement in the basin population ratio extended across the low-energy surface, we repeated the independent temperature-replica-exchange umbrella calculations with eight new ladders and retained both torsions. Each ladder used nine temperatures and retained 8,000 configurations per temperature after equilibration. Multistate Bennett reweighting at 300~K gave a basin difference of 1.926~kcal/mol, compared with 1.996~kcal/mol in the original reference. Two disjoint, restraint-balanced groups of four ladders gave 1.899 and 1.953~kcal/mol. Their surfaces differed by 0.072~kcal/mol RMS after removal of a constant offset over the cells used for comparison.

We used $15^\circ$ periodic bins and selected reference cells within 5~kcal/mol of the reference minimum with at least 50 effective frames in each reference group. Effective counts, $(\sum w)^2/\sum w^2$, quantify the concentration of the weights and do not account for temporal correlations. At each production checkpoint, configurations collected under the accumulated frozen biases were reweighted onto the same grid. Coverage is the fraction of the 80 reference cells containing at least five effective frames. At each time we compared only cells in which all three methods reached this count. We subtracted the mean signed difference over these cells before computing the unweighted RMS deviation. Low early errors on a small common region do not demonstrate accuracy elsewhere.

\begin{figure}[htbp]\centering\includegraphics[width=.99\linewidth]{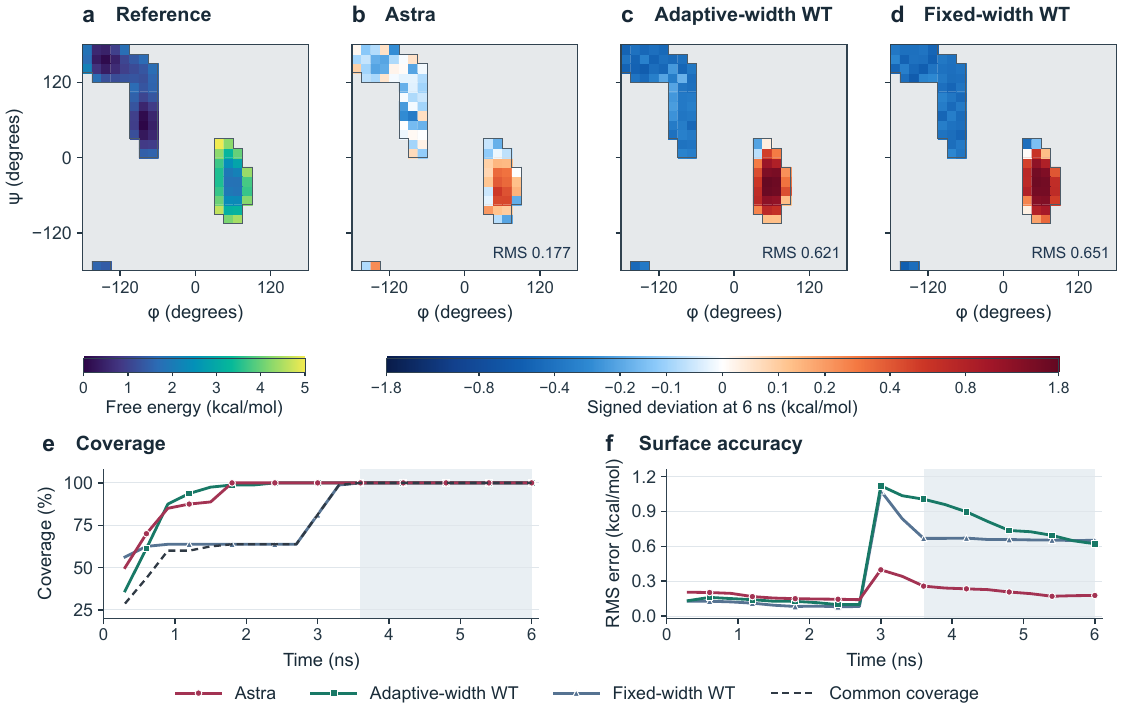}
\caption{\label{si:fig:11}Free-energy surfaces for the alanine dipeptide trajectories in Figure~\ref{fig:md}. (a) Reference free energy above its minimum in the 80 selected cells. Gray areas lie outside the scoring region. (b--d) Reweighted free energy at 6~ns minus the reference, after subtracting the mean difference over these cells. The three maps share an inverse hyperbolic sine color scale (width 0.2~kcal/mol) to resolve small deviations near zero (white). Blue indicates negative deviations. Orange and red indicate positive deviations, where the relative population was underestimated. RMS values are in kcal/mol. (e) Fraction of cells meeting the effective sample requirement for each method. The dashed curve gives the fraction meeting this requirement for all three methods. (f) RMS deviation over this common region. Shading in (e,f) marks the interval in which all methods met the requirement in all 80 cells.}\label{fig:surfaceaccuracy}\end{figure}

The common region in Figure~\siplotref{fig:surfaceaccuracy} grew from 51 cells at 2.7~ns to 65 at 3.0~ns and reached all 80 at 3.6~ns. The rise in RMS error at 3.0~ns coincided with expansion into cells outside the earlier comparison. From 3.6~ns onward, the comparisons cover the same cells at every checkpoint. At 6~ns, the ten reference cells whose centers fall inside C7ax had mean signed deviations of $+0.178$, $+0.773$, and $+0.909$~kcal/mol for Astra, adaptive-width WT, and fixed-width WT, respectively. These arithmetic means give equal weight to each cell. The basin free energy in Figure~\ref{fig:md}b instead uses the ratio of the total reweighted populations in the two cores.

\FloatBarrier

\clearpage
\subsection{Alanine dipeptide at a common starting state}\label{si:sec:2.5}
All 24 trajectories reached both C7eq and C7ax. Every trajectory overestimated $\Delta G$, with errors ranging from 0.291 to 2.884~kcal/mol. Astra gave a smaller absolute error than adaptive-width WT in all six matched sets and a smaller error than fixed-width WT in five. Fixed-width WT gave the smallest error in set~1 (Table~\ref{tab:dipeptidereps}).

\controlplot{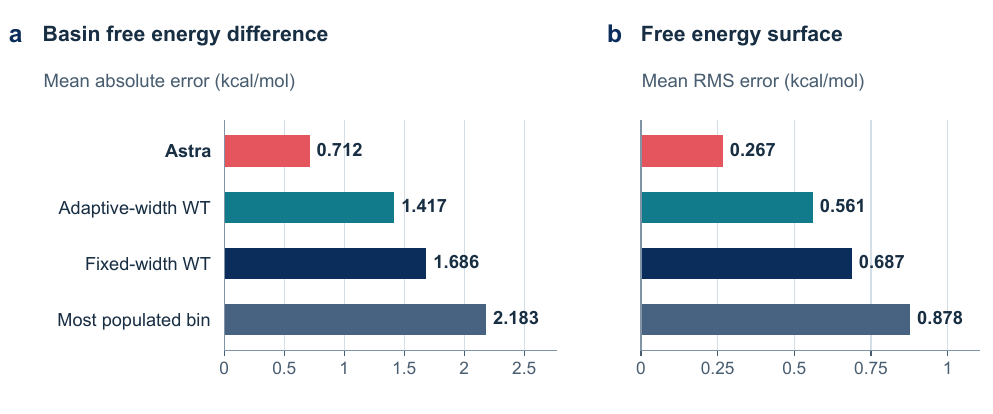}{\label{si:fig:12}Errors after 6~ns from the coordinates and velocities in Figure~\siplotref{si:fig:9}. Each bar gives the mean of six new trajectories. Both panels exclude the original runs in Figures~\ref{fig:md} and \siplotref{si:fig:9}. (a) Absolute error in $G(\mathrm{C7ax})-G(\mathrm{C7eq})$ relative to 1.9964~kcal/mol. (b) RMS error after subtraction of the mean offset over the same 80 reference cells for every trajectory. Each of the 80 cells had at least five effective frames per trajectory.\label{fig:dipeptidereps}}

Within each set the four methods started with zero accumulated bias and used matched Langevin noise. Each trajectory comprised 20 cycles of 300~ps. We combined the 180~ps collection windows by multistate Bennett reweighting as in Figure~\ref{fig:md}. The surface calculation used the separate torsion-resolved reference in Figure~\siplotref{si:fig:11}. The WT settings were fixed at the values selected in Section~\ref{si:sec:2}.

\begin{controltable}{\label{si:tab:8}Errors for six matched sets of alanine dipeptide trajectories (kcal/mol). Each numbered column follows the same set through both comparisons. The last column averages the six errors. For the surface we computed the RMS over cells before averaging over trajectories.\label{tab:dipeptidereps}}
\renewcommand{\arraystretch}{1.12}
\begin{tabular*}{.96\linewidth}{@{\extracolsep{\fill}}lrrrrrrr@{}}\toprule
Method & Set 1 & Set 2 & Set 3 & Set 4 & Set 5 & Set 6 & Mean\\\midrule
\multicolumn{8}{@{}l}{\textit{Absolute error in the basin free energy difference}}\\[2pt]
\basinRows\midrule
\multicolumn{8}{@{}l}{\textit{RMS error in the free energy surface}}\\[2pt]
\surfaceRows\bottomrule\end{tabular*}
\end{controltable}

\noindent\textbf{Direction and variation of the error.} Only two trajectories came within 0.5~kcal/mol of the reference, fixed-width WT in set~1 and Astra in set~6. The mean paired differences in absolute error, calculated as Astra minus comparator, were $-0.705$~kcal/mol for adaptive-width WT and $-0.973$~kcal/mol for fixed-width WT. The corresponding 95\% percentile intervals were $[-0.970,-0.440]$ and $[-1.542,-0.385]$~kcal/mol. We enumerated all $6^6=46{,}656$ ordered samples of six complete pairs with replacement. These intervals describe variation at this starting state with the reference held fixed.

\noindent\textbf{Sensitivity to collection windows.} We omitted one of the 20 windows at a time and repeated the reweighting. The reduction in mean absolute error relative to adaptive-width WT ranged from 0.275 to 0.834~kcal/mol. In a separate check, discarding the first 30, 60 or 90~ps of each collection window left reductions of 0.751, 0.768 and 0.715~kcal/mol, respectively. All these estimates use the 24 trajectories in Table~\ref{tab:dipeptidereps}.

\clearpage
\subsection{Choosing Gaussian centers with widths and heights recorded from Astra}\label{si:sec:2.6}
Across the six dipeptide trajectories, Astra added bias in 52 of 60 cycles in the first 3~ns and 21 of 60 in the last 3~ns (Figure~\siplotref{fig:replay}a). In the 73 cycles with new deposits, both angular widths lay between $20^\circ$ and $40^\circ$, with a median of $25^\circ$ for each torsion. We tested how much of the observed accuracy a density rule could recover using these recorded settings.

\controlplot{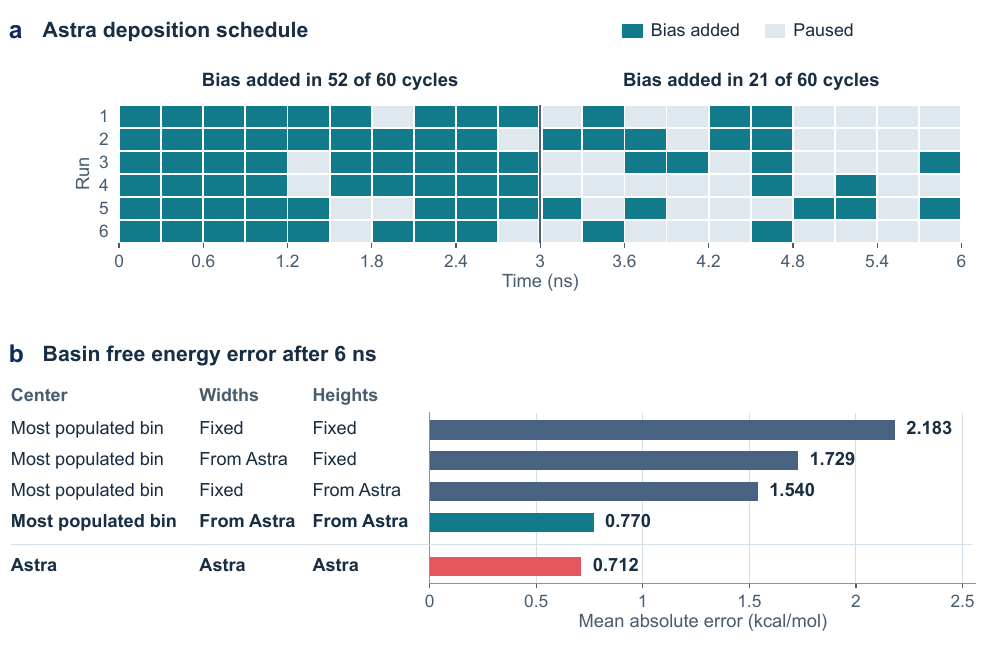}{\label{si:fig:13}Bias deposition in alanine dipeptide. (a) Each cell covers one 300~ps cycle. A pause leaves the accumulated potential in place. (b) Each bar averages six absolute errors. In the first four rows the density rule selected centers from its own samples. \emph{From Astra} indicates settings copied from a completed Astra run. In the last row Astra chose all settings during the simulation.\label{fig:replay}}

In each cycle the density rule chose the sampled candidate nearest the center of the most populated $30^\circ\times30^\circ$ cell. Fixed settings were $12^\circ$ along each torsion and nominal heights of 1.0 and 0.2~kcal/mol for targeted and regular deposition. From each Astra run we copied both widths, both heights, or all four values for each cycle. Copying heights also reproduced pauses. The actual deposited heights could differ as the local bias evolved.

\begin{controltable}{\label{si:tab:9}Absolute errors in $\Delta G$ for each matched set and mean surface RMS error across the six sets (kcal/mol). The first and last rows reuse the trajectories for the density rule with fixed settings and for Astra in Table~\ref{tab:dipeptidereps}. The three intermediate rows use new trajectories.\label{tab:replay}}
\begin{tabular*}{.98\linewidth}{@{\extracolsep{\fill}}lrrrrrrr@{}}\toprule
Settings & Set 1 & Set 2 & Set 3 & Set 4 & Set 5 & Set 6 & Surface RMS\\\midrule
\scheduleRows\bottomrule\end{tabular*}
\end{controltable}

With the density rule choosing centers, copying all four values reduced the absolute error in every set relative to fixed widths and heights. Astra gave a smaller error than this rule in three sets and a larger one in three. The mean paired difference was $-0.057$~kcal/mol with a 95\% percentile interval of $[-0.374,0.190]$~kcal/mol. We added these controls after inspecting the paired results. They show how much of the observed reduction in error a simple choice of centers could reproduce with the completed Astra schedules. Whether an independent rule could generate comparable schedules during sampling remains open.

\clearpage
\subsection{Conformer coverage in alanine tetrapeptide and crystalline ibuprofen}\label{si:sec:2.7}\label{sec:coverage}
In three new sets per system, Astra visited all eight tetrapeptide states within 1.58~ns and all six crystal cores within 1.04~ns. Neither WT method reached all six cores in 6~ns. To separate center selection from the amount of bias deposited, we fixed widths and nominal heights.

\controlplot{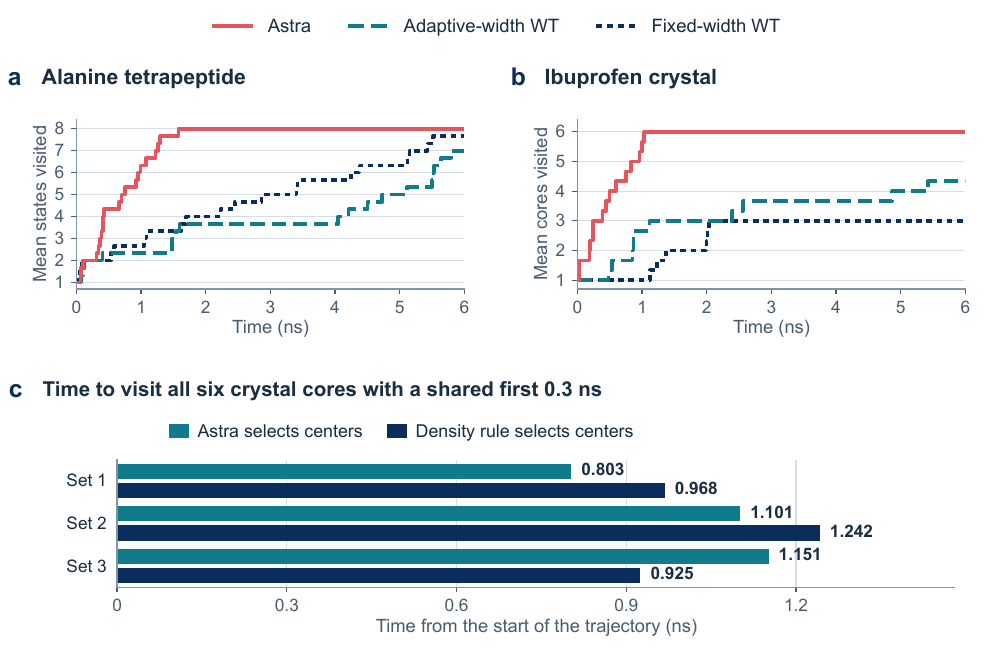}{\label{si:fig:14}(a,b) Mean number of distinct states or cores visited in three runs per method, including the starting state. (c) Each pair shares the first 300~ps (included in the times), widths and nominal heights. The density rule reached all six cores earlier than Astra in set~3.\label{fig:coverage}}

\begin{controltable}{\label{si:tab:10}Times to complete coverage and to the first visit to any of c4--c6 (ns). Dashes mark events unobserved by 6~ns. The final column gives the mean sum of deposited Gaussian coefficients (kJ/mol) for the crystal. The tetrapeptide control uses Astra's recorded settings and the density rule for centers.\label{tab:visits}}
\begin{tabular*}{\linewidth}{@{\extracolsep{\fill}}llrrrrrrr@{}}\toprule
& & \multicolumn{3}{c}{All states or cores} & \multicolumn{3}{c}{First of c4--c6} & Mean\\
\cmidrule(lr){3-5}\cmidrule(lr){6-8}
System & Policy & Set 1 & Set 2 & Set 3 & Set 1 & Set 2 & Set 3 & sum\\\midrule
\visitRows\bottomrule\end{tabular*}
\end{controltable}

\noindent\textbf{Crystal controls.} In the last three rows of Table~\ref{si:tab:10}, widths were $35^\circ$. We added a 1.5~kcal/mol Gaussian every 300~ps and regular deposits every 2~ps with an initial height of 0.6~kcal/mol. Despite a single initial center, independent runs diverged within 300~ps in sets~1 and 2. For \emph{Rule after 0.3~ns}, we switched to the density rule at 300~ps, retaining Astra's coordinates, velocities and bias. The same three sets gave mean times of 1.019~ns with Astra and 1.045~ns with the rule to reach all six cores. Set~3 had already reached one of c4--c6 at 300~ps.

No run showed a continuous stay of 5~ps in any one of c4--c6 at 20~fs resolution. These visits measure exploration under bias. After scaling the recorded hill heights by $4/5$, the mean coefficient sum for the full Astra policy was 2.63 and 1.90 times that of adaptive- and fixed-width WT, respectively. This sum does not measure thermodynamic work.
% ===== end si-md.tex =====
\clearpage%
% ===== si-meci.tex =====
\section{Minimum-energy conical intersection searches}\label{si:sec:3}

\noindent\textbf{One Q-Chem optimization per molecule (Figure~\ref{fig:meci}c).} For 240 of 242 molecules, the expert began by optimizing the geometry with the default penalty function in Q-Chem 5.3. We excluded molecules 223 and 241 from all comparisons because the expert began with the branching-plane method for these molecules. We retained the original molecule numbers.

Q-Chem used spin-flip time-dependent density functional theory with $\omega$B97X-D/def2-SVP, an initial penalty weight $\sigma=3.5$ and a regularization parameter $\alpha=0.020$~Ha. The program automatically increased $\sigma$ during 119 optimizations. These changes occur within one optimization. We excluded any separate calculations that the expert subsequently launched. Of the 240 optimizations, 106 converged (44.2\%) and 98 yielded candidates accepted by manual review (40.8\%). The authors supplied these totals without identifying which 98 molecules passed.

\medskip\noindent\textbf{Additional optimizations and calendar days (Figure~\ref{fig:meci}d).} Zhang et al. (J. Chem. Theory Comput. 2026, 22, 8825--8835) used 228 structure-matched molecules for modeling. Our comparison uses the 240 molecules selected above from their calculation records. Including further optimizations, the expert accepted 247 results from 583 calculations. Eleven molecules yielded multiple accepted results, giving 235 distinct molecules with accepted candidates.

The project team identified May--August 2024 as the expert's main search period. The calculations that supplied the reported gaps for 186 molecules span 25 May through 22 August (90 calendar days). Of the other 49 gap records, 48 date to 2021--2022 and one to January 2025. For 21 molecules the expert ran a later calculation after obtaining the reported gap.

AE-MECI ran two batches on 20--23 November and 29 November--1 December 2026 (UTC+8). The 12 calendar days include the intervening dates. The command-line software recorded the first 21 searches and the job controller recorded the remaining 219. The two batches yielded accepted candidates for 18 and 218 molecules, respectively.

Day~1 marks the start of each search period. We counted each molecule at most once per curve. For the expert, we used the 186 gap calculation dates in the main period. For AE-MECI, we used the last recorded end date for each of the 236 successful searches. Some intervals cover only part of a calculation. These dates cannot establish time to acceptance, speedup or savings in labor.

\medskip\noindent\textbf{AE-MECI implementations.} We evaluated AE-MECI with Opus 5.5 and with Codex (GPT-6.2-Sol) on the same 240 molecules. Both used the spin-flip Tamm--Dancoff approximation in GPU4PySCF. The benchmark specified the electronic structure settings and assessed the target states, molecular connectivity, energy gap and seam gradient. The gap limit was $10^{-3}$~Ha, and the root-mean-square (RMS) seam gradient limit was $3\times10^{-4}$~Ha/bohr. Each molecule counted once per implementation if any optimization yielded an accepted candidate.

\begin{controltable}{\label{si:tab:11}Results for the same 240 molecules. The fourth column counts accepted candidates for which the search also yielded the required records of execution. GPU hours include unsuccessful calculations.}
\begin{tabular*}{.98\linewidth}{@{\extracolsep{\fill}}lrrrrr@{}}\toprule
Method & Accepted & Rate & With run records & Total GPU h & GPU h per candidate \\\midrule
Opus 5.5 & 236 & 98.3\% & 225 & 1497.40 & 6.34 \\
Codex & 198 & 82.5\% & 188 & 572.54 & 2.89 \\
\bottomrule\end{tabular*}
\end{controltable}

After a candidate met the benchmark criteria, Opus 5.5 could continue to gather the required records of execution. Codex could stop once the candidate met the criteria. The costs in Table~\ref{si:tab:11} reflect these different stopping rules.

\begin{controltable}{\label{si:tab:12}Paired outcomes for Opus 5.5 and Codex. Each entry counts molecules.}
\begin{tabular*}{.92\linewidth}{@{\extracolsep{\fill}}lrrr@{}}\toprule
 & Codex accepted & Codex unsuccessful & Total \\\midrule
Opus 5.5 accepted & 196 & 40 & 236 \\
Opus 5.5 unsuccessful & 2 & 2 & 4 \\
Total & 198 & 42 & 240 \\
\bottomrule\end{tabular*}
\end{controltable}

Opus 5.5 returned 38 more accepted candidates overall and used 6.34 GPU hours per acceptance compared with 2.89 for Codex (Figure~\siplotref{fig:mecitraces}a,b). The two implementations differed on 42 molecules (Table~\ref{si:tab:12}). The Codex total includes molecule 178, for which independent checks of energy and connectivity were incomplete. Excluding this candidate would reduce the Codex count to 197. The comparison includes differences in the models, command-line tools and stopping rules.

\begin{controltable}{\label{si:tab:13}Available diagnostics for accepted candidates. Gap, Both spins, Steps and Seam count candidates with a reported gap, both $\langle S^2\rangle$ values, an optimization step count and an RMS seam gradient, respectively.}
\begin{tabular*}{.99\linewidth}{@{\extracolsep{\fill}}lrrrrrrrr@{}}\toprule
Method & Accepted & Gap & Both spins & Steps & Seam & Clean & Contaminated & Unclassified \\\midrule
Opus 5.5 & 236 & 236 & 236 & 234 & 217 & 12 & 223 & 1 \\
Codex & 198 & 198 & 198 & 198 & 170 & 20 & 178 & 0 \\
\bottomrule\end{tabular*}
\end{controltable}

Across the two implementations, all 434 accepted candidates had $\langle S^2\rangle<1.2$ for both states. Among the classified candidates, both values were below 0.5 for the 32 marked clean. At least one value was 0.5 or higher for the 401 marked contaminated. Section~\ref{sec:singlets} applies the additional spin screen to candidates with both numerical convergence checks available.

\clearpage
\subsection{How AE-MECI conducts a search}\label{si:sec:3.1}
AE-MECI uses Opus 5.5 to prepare scripts, submit calculations and inspect their output. For one molecule the LLM can repeat an optimization with new settings or switch between the penalty and branching-plane methods (Figure~\ref{fig:meci}b). During each optimization the solver evaluates electronic energies and gradients and updates the nuclear coordinates.

\medskip\noindent\textbf{Methods used to obtain the accepted geometries.} We matched each of the 236 accepted candidates to its optimization using the molecule and calculation identifiers. The penalty method produced 153 of these geometries and the branching-plane method produced 82. The method was not recorded for molecule 074. These counts alone cannot give the success rate of either method because they exclude unsuccessful optimizations.

\begin{figure}[!ht]\centering\includegraphics[width=.97\linewidth]{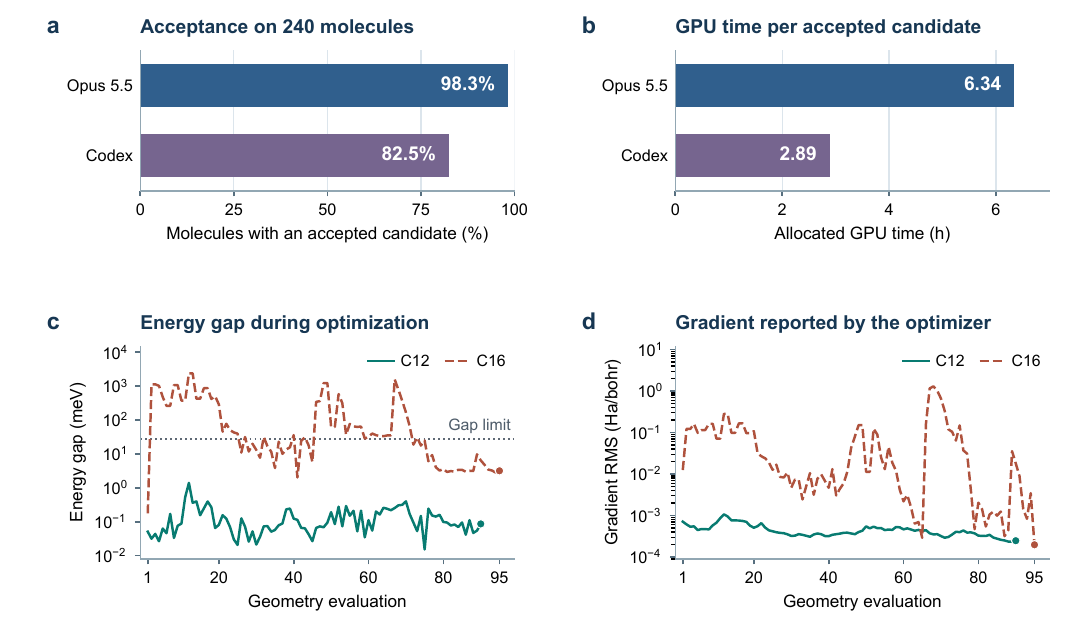}
\caption{\label{si:fig:15}AE-MECI implementations and selected optimization histories. (a) Acceptance over the same 240 molecules. (b) Total GPU hours for all jobs divided by the number of accepted molecules. (c,d) Opus 5.5 searches for 2,4-NCH$_3$-Pyr (C12, branching plane) and 4-CHO-Pyr (C16, penalty function). Dots mark the final values. The dotted line marks the 27.21~meV gap criterion. Panel d shows the RMS gradient reported by each optimizer. The benchmark uses a separate projected gradient. Both candidates met its criteria, although the search logs lacked some of the records required to verify execution. Figure~\siplotref{fig:singlets} shows the singlet calculations at the selected geometries.}\label{fig:mecitraces}\end{figure}\FloatBarrier

\noindent\textbf{Different optimizers for different searches.} For C12, Opus 5.5 used the branching-plane method with the internal optimizer. For C16, it used the penalty function with geomeTRIC. Each allowed 200 steps. The runs ended after 90 and 95 evaluations, respectively (Figure~\siplotref{fig:mecitraces}c,d). Their final RMS seam gradients were $2.88\times10^{-4}$ and $1.52\times10^{-4}$~Ha/bohr.

\medskip\noindent\textbf{Five optimizations of C16.} The records for this molecule include three branching-plane and two penalty searches. Two branching-plane optimizations and one penalty optimization exceeded the gap limit. Another branching-plane optimization ended with a gap of 0.131~meV and an RMS seam gradient of $4.51\times10^{-3}$~Ha/bohr. The gradient exceeded the limit by a factor of 15. A penalty optimization met both criteria. These are separate optimizations, and the selected electronic roots varied. We therefore cannot isolate the effect of changing the optimization method.

\begin{figure}[!ht]\centering\includegraphics[width=.99\linewidth]{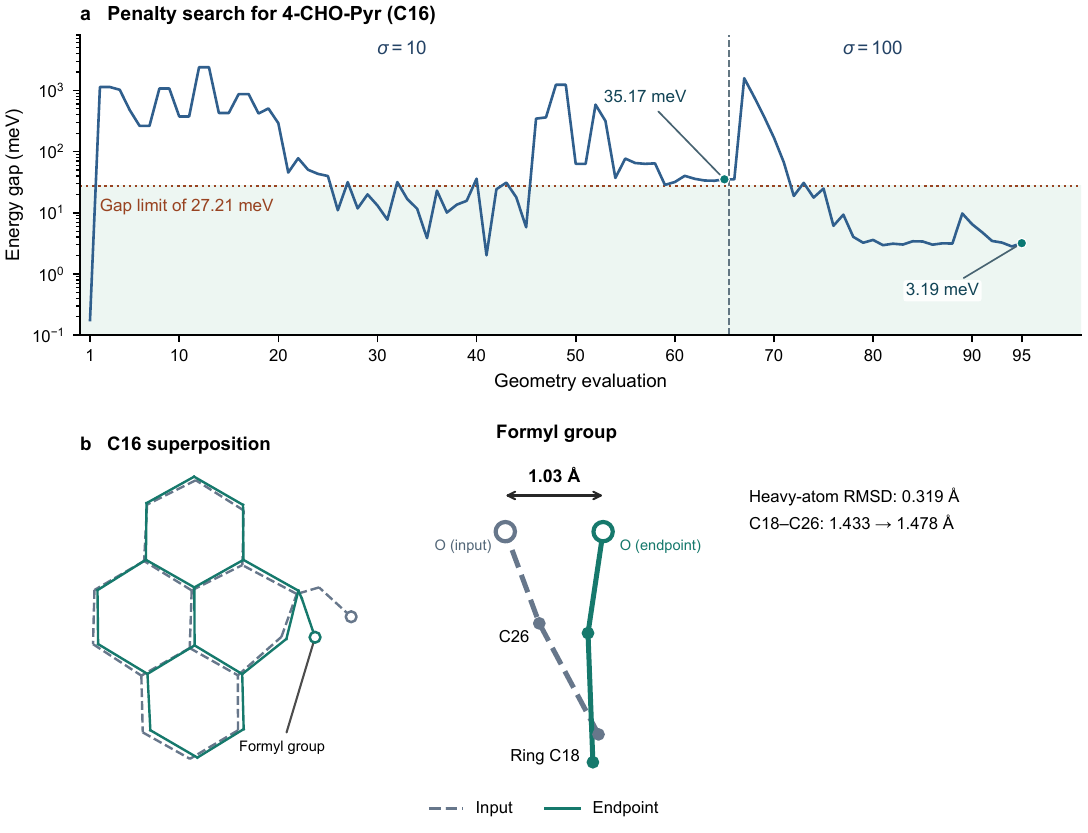}
\caption{\label{si:fig:16}Penalty optimization and structural change for the accepted C16 candidate. (a) The vertical dashed line separates the two penalty weights in the accepted C16 optimization. The dotted line is the gap limit. The two marked points show the final gap at each weight. A point in the shaded region satisfies the gap criterion but may still fail the seam-gradient test. (b) The starting geometry (Input) and optimized geometry (Endpoint) after alignment. The enlarged view places the displacement of the formyl oxygen in the projection plane. The arrow gives the straight-line distance between the two oxygen positions after alignment.}\label{fig:mecistructures}\end{figure}

\medskip\noindent\textbf{Automatic adjustment of the penalty weight.} For the accepted C16 search, the input set $\sigma=10$ and $\alpha=0.020$~Ha. After evaluation 65, the optimizer had converged for that penalty weight, but the gap remained at 35.17~meV. The solver increased $\sigma$ to 100 and continued through evaluation 95, ending at 3.19~meV (Figure~\siplotref{fig:mecistructures}a). This increase followed the numerical penalty schedule. The calculation logs show the settings but do not identify the model response that specified each one.

\clearpage
\FloatBarrier

\noindent\textbf{Structural change in C16.} We superposed the 18 heavy atoms of the starting and final C16 geometries by least squares, retaining the archived atom order and using a proper rotation without rescaling. The heavy-atom RMS displacement was 0.319~\AA. The formyl oxygen moved the most (1.03~\AA), and the C18--C26 bond length increased from 1.433 to 1.478~\AA\ (Figure~\siplotref{fig:mecistructures}b). The optimization preserved molecular connectivity. The two $\langle S^2\rangle$ values were 1.173 and 0.270, so the benchmark classified this candidate as spin-contaminated.

\medskip\noindent\textbf{From a candidate to a state assignment.} The benchmark assesses the spin-flip states available to the search. A small gap and a small projected gradient do not determine whether the chosen pair represents the two lowest singlets. We therefore examined the same nuclear coordinates in independent singlet calculations for C12 and C16. For these two molecules we had the starting and final coordinates and the complete sequence of optimization steps.

\clearpage
\subsection{Singlet energy gaps at the optimized geometries}\label{si:sec:3.2}\label{sec:singlets}
Opus 5.5 returned 236 accepted candidates for 240 molecules. Of these, 217 have recorded values for both the gap and the projected gradient. All 217 meet both limits. Nine also have $\langle S^2\rangle<0.5$ for both states (Table~\ref{tab:registry}). We examined the optimized geometries of C12 and C16. Both failed the additional spin screen.

\begin{controltable}{\label{si:tab:14}Numerical checks on the candidates accepted for each implementation. The two limits are 1~mHa for the gap and $3\times10^{-4}$~Ha/bohr for the projected gradient RMS. The last column applies the additional spin screen to those pairs. Table~\ref{si:tab:11} gives the counts with the required run records.\label{tab:registry}}
\begin{tabular*}{.96\linewidth}{@{\extracolsep{\fill}}lrrrr@{}}\toprule
Workflow & Accepted & Gradient missing & Both limits & Both limits and spin screen \\\midrule
\recordRows\bottomrule\end{tabular*}
\end{controltable}

For C12 and C16, the benchmark projects the mean state gradient perpendicular to the gradient difference and divides its remaining norm by $\sqrt{3N}$ for $N$ atoms. In C12 all 90 evaluations met the gap limit. Only the last also met the gradient limit. In C16, 40 of 95 evaluations met the gap limit and eight met both limits. None of the nine evaluations meeting both limits passed the spin screen.

\controlplot{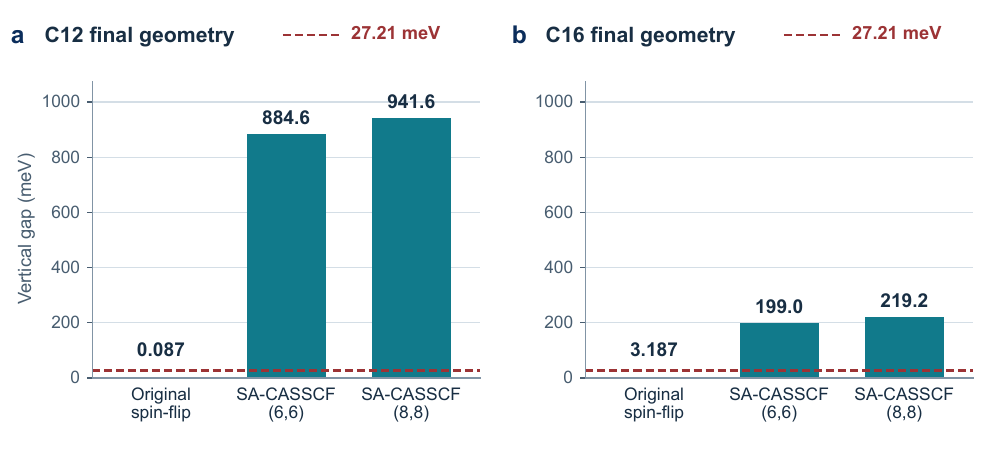}{\label{si:fig:17}Vertical energy gaps at the optimized geometries of C12 and C16. The spin-flip gaps of 0.087 and 3.187~meV fall below the 1~mHa threshold (dashed lines). Both singlet calculations gave larger gaps at the same nuclear coordinates.\label{fig:singlets}}

\begin{controltable}{\label{si:tab:15}Singlet gaps (meV) at the starting and final geometries. Each active space is specified by its number of electrons and spatial orbitals. CASCI retains the initial orbitals. SA-CASSCF optimizes them for the two states with equal weights.\label{tab:singlets}}
\begin{tabular*}{.96\linewidth}{@{\extracolsep{\fill}}llrrrr@{}}\toprule
Case & Geometry & CASCI (6,6) & CASCI (8,8) & SA-CASSCF (6,6) & SA-CASSCF (8,8)\\\midrule
\gapRows\bottomrule\end{tabular*}
\end{controltable}

We used PySCF 2.7.0 with def2-SVP for complete active space configuration interaction (CASCI) and state-averaged complete active space self-consistent field (SA-CASSCF) calculations. The initial active spaces comprised the three or four highest occupied and the same number of lowest unoccupied restricted Hartree--Fock orbitals. All 16 calculations converged. At the optimized geometries, squared overlaps of corresponding SA-CASSCF singlet wave functions between the two active spaces were 0.927 and 0.936 for C12 and 0.913 and 0.914 for C16. In C12 the smallest singular value of the overlap between the initial and optimized active orbitals was about 0.029.

The singlet states were well separated at both optimized geometries. The original spin-flip wave functions were unavailable for state matching. These two cases provide no estimate of the fraction of candidates that are minima on a singlet crossing seam.
% ===== end si-meci.tex =====
% ===== end supporting.tex =====
\end{document}